\documentclass[aps,prd,twocolumn,amsmath,amssymb,nofootinbib,floatfix,superscriptaddress]{revtex4-2}
\usepackage[T1]{fontenc}
\usepackage[utf8]{inputenc}
\usepackage{graphicx}
\usepackage{booktabs}
\usepackage{orcidlink}
\usepackage{bm}
\usepackage{mathrsfs}
\usepackage{microtype}
\usepackage{hyperref}
\usepackage{xcolor}
\colorlet{RevisionOrange}{black}
\DeclareRobustCommand{\rev}[1]{\textcolor{RevisionOrange}{#1}}
\newcommand{\cF}{\mathcal F}
\newcommand{\cG}{\mathcal G}
\newcommand{\cL}{\mathcal L}
\newcommand{\dd}{\mathrm d}
\newcommand{\ee}{\mathrm e}

\newcommand{\emass}{E_{\rm em}}
\makeatletter
\AtBeginDocument{\immediate\write\@auxout{\string\citation{apsControl}}}
\makeatother
\begin{document}

\title{Polarized lensing and gravitational wave radiation from rational-exponential magnetic black holes}

\author{Ali \"Ovg\"un\orcidlink{0000-0002-9889-342X}}
\email{ali.ovgun@emu.edu.tr}
\affiliation{Physics Department, Faculty of Arts and Sciences, Eastern Mediterranean University, Famagusta, 99628 North Cyprus via Mersin 10, T\"urkiye}

\author{Reggie C. Pantig\orcidlink{0000-0002-3101-8591}}
\email{rcpantig@mapua.edu.ph}
\affiliation{Physics Department, School of Foundational Studies and Education, Map\'ua University, 658 Muralla St., Intramuros, Manila 1002, Philippines}

\author{G. Lambiase\orcidlink{0000-0001-7574-2330}}
\email{lambiase@sa.infn.it}
\affiliation{Dipartimento di Fisica ``E.R. Caianiello'', Universit\`a degli Studi di Salerno, Via Giovanni Paolo II, 132, 84084 Fisciano (SA), Italy}
\affiliation{Istituto Nazionale di Fisica Nucleare, Gruppo Collegato di Salerno, Sezione di Napoli, Via Giovanni Paolo II, 132, 84084 Fisciano (SA), Italy}
\begin{abstract}

We construct exact magnetic black holes in rational-exponential nonlinear electrodynamics. The solution has a weighted incomplete-beta mass function and finite central curvature when its mass equals the electromagnetic self-energy. A uniform ordering places the degeneracy of one electromagnetic characteristic inside the event horizon of every asymptotically flat, curvature-regular black hole in the stated parameter range. The nonextremal exteriors satisfy established sufficient conditions for coupled gravitational-electromagnetic mode stability. A second-invariant interaction changes one polarization at fixed spacetime geometry. We derive the exact locus on which the two capture edges coincide and show that the leading differential weak-bending coefficient can distinguish every coupling pair on this locus. The logarithmic strong-deflection coefficients also split in the fiducial example, giving a $12.9\%$ difference in the limiting full-turn offset ratios at the displayed large coupling. For an incoherent intrinsic emission source the modes give radial and tangential screen polarizations, and uniform backlighting gives a fully polarized annulus when the capture edges are distinct. At fixed mass and charge, the regularity constraint makes the horizons approach each other as the deformation increases. We derive the magnetic first law in the full solution family. For neutral bound orbits we calculate conservative frequencies and leading-quadrupole snapshots. A mass- and charge-matched Reissner--Nordstr\"om control isolates a fiducial nonlinear ISCO shift of $0.024\%$.

\end{abstract}

\maketitle

\section{Introduction}\label{sec:introduction}
Nonlinear electrodynamics (NED) provides a covariant setting in which the gravitational field, the electromagnetic response, and the propagation of light can be studied within one matter theory. Its historical motivation includes modifying the large-field behavior of Maxwell electrodynamics, as in the Born-Infeld construction, while its modern applications range from effective field theory to gravitating compact objects \cite{BornInfeld1934,Sorokin2022}. Coupling nonlinear electromagnetic stresses to general relativity can change the central geometry, horizon structure, and relation between charge and mass. Magnetic solutions with finite central curvature have been constructed both from specified actions and by reconstructing a material theory from geometric data \cite{Bronnikov2001,FanWang2016,Bronnikov2022}. These constructions require a distinction between couplings that define the theory and integration constants that identify its black-hole solutions.

\begingroup\color{RevisionOrange}
Finite central curvature and electromagnetic propagation impose distinct conditions. A magnetic invariant can diverge at a center with finite stress, and the principal part of the matter equations can degenerate at a finite radius~\cite{Bokulic2022,Bronnikov2022}. In NED the action derivatives determine the two characteristic cones, whose hyperbolicity must be examined separately from the background stress and energy conditions~\cite{Novello2000,ObukhovRubilar2002,Abalos2015,RussoTownsend2024}. General restrictions on causal NED black holes and studies of light rings in horizonless NED geometries illustrate the role of the matter response~\cite{RussoTownsend2026,MurkSoranidis2024}.

Rational and exponential electromagnetic black holes are established examples~\cite{Kruglov2017,Kruglov2021,Kruglov2023}. Our deformation has a bounded magnetic exponent and a convergent exact mass integral. Quartic NED studies illustrate how the strong-field matter terms enter thermodynamics and optical trapping~\cite{Croney2025,Croney2026}. We prove a uniform horizon-ordering result for the saturating model and combine it with the magnetic perturbation criteria of Refs.~\cite{MorenoSarbach2003,Nomura2020} to establish coupled exterior mode stability on the nonextremal regular branch.

Effective-metric capture has been calculated for rational NED and for regular charged black holes, and two-invariant NED can give separate capture edges~\cite{RationalShadow2024,dePaula2023,dePaula2026,Battista:2026nsx}. Polarized synchrotron ray tracing has also been performed on a magnetic Bronnikov background~\cite{Tlemissov2025}. Nomura et al.~\cite{Nomura2020} described magnetic solutions with second-invariant terms that enter the perturbations at fixed geometry. Strong bending has also been studied for magnetic NED~\cite{Waseem2025}. Here we vary the second-invariant interaction at fixed geometry and ask what remains measurable when the two capture edges coincide. We obtain an exact coupling locus for equal capture and identify the differential weak deflection that breaks the resulting degeneracy. The near-critical logarithm gives an independent diagnostic through the spacing of successive winding trajectories. We use the ray velocities for these observables and the wave covectors for frequency shifts~\cite{dePaula2025}.

For intrinsic NED radiation we propagate the two eigenmodes with a prescribed incoherent occupation source. Their screen electric axes are radial and tangential, and the sign of the Stokes difference in this basis determines the orientation of the polarization-selective capture annulus. A Maxwell test field with an equatorial synchrotron prescription gives a metric-only reference~\cite{NEDPOLNarayan2021,NEDPOLGelles2021,NEDPOLHuang2026,Ovgun:2026hsr}.

Neutral compact bodies follow timelike geodesics of the spacetime metric at leading order in the small mass ratio. The zoom-whirl taxonomy of Ref.~\cite{NEDGWLevin2008} has been applied to compact-object models in modified gravity and to charged and environmental backgrounds~\cite{Tu:2023xab,Yang:2024lmj,Kumar:2026hfx,Lu:2025xlp,Ali:2026zxc,He:2026txc,Lu:2025cxx,Junior:2024tmi,Heidari:2026eim,Rawat:2026vqa,Sharipov:2025yfw,Alloqulov2025,Haroon2025}. In particular, Ref.~\cite{Ali:2026zxc} gives geodesic-plus-quadrupole waveforms for an electric NED black hole. Here a mass- and charge-matched Reissner--Nordstr\"om control isolates the nonlinear contribution. We use the leading mass quadrupole in the numerical-kludge prescription~\cite{NEDGWBabak2007}, retaining radial velocities and accelerations. The snapshots describe conservative source motion with flat-space quadrupole emission. The quadrupole fluxes~\cite{NEDGWPeters1964} quantify when accumulated orbital losses become important relative to the separatrix gap.

Sections~\ref{sec:theory}--\ref{sec:stability} establish the magnetic solution, the horizon ordering, and exterior stability. Sections~\ref{sec:optics} and \ref{sec:polarization} develop the lensing and polarized transfer. Sections~\ref{sec:thermo} and \ref{sec:gw} treat the constrained thermodynamics and neutral orbits.
\par\endgroup

\section{Theory and magnetic field equations}\label{sec:theory}
\subsection{Action, domain, and weak-field normalization}
We use $G_N=c=1$, signature $(-,+,+,+)$, and invariants
\begin{equation}
 \cF=\frac14F_{\mu\nu}F^{\mu\nu},\qquad
 \cG=\frac14F_{\mu\nu}\widetilde F^{\mu\nu}.
\end{equation}
The action is
\begin{equation}\label{eq:action}
 S=\frac{1}{16\pi}\int\dd^4x\sqrt{-g}
 \left[R-2\Lambda+4\cL(\cF,\cG)\right],
\end{equation}
where
\begin{align}
 \cL(\cF,\cG)&=\ell(\cF)+\frac{\eta\cG^2}{1+\delta\alpha\cF},\label{eq:Lfull}\\
 \ell(\cF)&=-\frac{\cF}{1+\alpha\cF}
 \exp\!\left[-\frac{\gamma\alpha\cF}{1+\alpha\cF}\right].\label{eq:L}
\end{align}
We restrict to
\begin{equation}\label{eq:range}
 \alpha>0,\quad 0\leq\gamma\leq1,\quad\eta\geq0,\quad\delta\geq0.
\end{equation}
\begingroup\color{RevisionOrange}
Here $[\alpha]=[\eta]=L^2$, while $\gamma$ and $\delta$ are dimensionless. The signs derived below hold for the range in Eq.~\eqref{eq:range}. Setting $\eta=0$ gives a one-invariant theory, and $\gamma=\eta=0$ recovers rational electrodynamics with the identification $\alpha=2\beta$~\cite{Kruglov2023}.
\par\endgroup

The sign $+4\cL$ in Eq.~\eqref{eq:action} is fixed by the Maxwell limit $\cL=-\cF+\cdots$. The weak-field series is
\begin{align}
 \cL={}&-\cF+(1+\gamma)\alpha\cF^2+\eta\cG^2\nonumber\\
 &-\left(1+2\gamma+\frac{\gamma^2}{2}\right)\alpha^2\cF^3
 -\eta\delta\alpha\cF\cG^2+\cdots .\label{eq:Lseries}
\end{align}
If $F_C=F_{\mu\nu}F^{\mu\nu}=4\cF$ and $G_C=4\cG$, the quartic terms in $4\cL$ match the normalization of Ref.~\cite{Croney2025} with
\begin{equation}\label{eq:matching}
 a_C=\frac{(1+\gamma)\alpha}{4},\qquad b_C=\frac{\eta}{4}.
\end{equation}
\begingroup\color{RevisionOrange}
The coefficients in Eq.~\eqref{eq:matching} match the quartic weak-field theory. Equations~\eqref{eq:Lfull} and \eqref{eq:L} fix the higher-order coefficients of the present model.

Both denominators are positive on the magnetic branch $\cF\geq0$. On the electric side the rational factor is singular at $\cF=-1/\alpha$, and the second term can introduce another pole when $\delta>0$. For the magnetic analysis we use the variables
\par\endgroup
\begin{equation}
 x=\alpha\cF,\qquad z=\frac{x}{1+x}
\end{equation}
\begingroup\color{RevisionOrange}
which give $0\leq z<1$ and $\ell=-z\ee^{-\gamma z}/\alpha$.
\par\endgroup

\subsection{Variation and spherical reduction}
Varying Eq.~\eqref{eq:action} gives
\begin{align}
 G_{\mu\nu}+\Lambda g_{\mu\nu}&=8\pi T_{\mu\nu},\label{eq:Einstein}\\
 4\pi T_{\mu\nu}&=-\cL_{\cF}F_{\mu\rho}F_\nu{}^\rho
 +(\cL-\cG\cL_{\cG})g_{\mu\nu},\label{eq:stress}\\
 \nabla_\mu(\cL_{\cF}F^{\mu\nu}
 +\cL_{\cG}\widetilde F^{\mu\nu})&=0,\qquad
 \nabla_\mu\widetilde F^{\mu\nu}=0.\label{eq:Maxwell}
\end{align}
Subscripts on $\cL$ denote partial derivatives. We take a nonzero magnetic charge $q$,
\begin{equation}\label{eq:monopole}
 F_{\theta\varphi}=q\sin\theta,\quad
 \cF=\frac{q^2}{2r^4},\quad\cG=0,
\end{equation}
with $q=(4\pi)^{-1}\int_{S^2}F$. The gauge potential can be defined on the usual two angular patches. Equation~\eqref{eq:Maxwell} is satisfied for $r>0$: $\cL_{\cG}=0$ on the background, and the remaining angular divergence vanishes. The second-invariant interaction is absent from the background stress tensor because both the interaction and its first derivatives vanish at $\cG=0$.

Starting with $-\ee^{2\psi(r)}f(r)\dd t^2+\dd r^2/f(r)+r^2\dd\Omega^2$, the equality $T^t{}_t=T^r{}_r$ gives $\psi'=0$. After normalizing time,
\begin{equation}\label{eq:metric}
 \dd s^2=-f(r)\dd t^2+\frac{\dd r^2}{f(r)}+r^2\dd\Omega^2,
\end{equation}
where
\begin{equation}\label{eq:massansatz}
 f(r)=1-\frac{2m(r)}r-\frac{\Lambda r^2}{3}.
\end{equation}
The stress eigenvalues are
\begin{equation}\label{eq:pressures}
 \rho=-\frac{\ell}{4\pi},\quad p_r=-\rho,\quad
 p_t=\frac{\ell-2\cF\ell_{\cF}}{4\pi}.
\end{equation}
It is useful to define
\begin{equation}\label{eq:r0}
 r_0^4=\frac{\alpha q^2}{2},\quad
 x=\frac{r_0^4}{r^4},\quad z(r)=\frac{r_0^4}{r^4+r_0^4}.
\end{equation}
Then $\ell(r)=-z(r)\ee^{-\gamma z(r)}/\alpha$ and the independent radial mass equation is
\begin{equation}\label{eq:mprime}
 m'=-r^2\ell
 =\frac{q^2r^2}{2(r^4+r_0^4)}\ee^{-\gamma r_0^4/(r^4+r_0^4)}.
\end{equation}
This quantity is strictly positive. The angular Einstein equation follows without an additional integration constant. Indeed, $\cF'=-4\cF/r$ implies
\begin{equation}\label{eq:angular}
 -\frac{m''}{r}=2(\ell-2\cF\ell_{\cF})=8\pi p_t.
\end{equation}
\begingroup\color{RevisionOrange}
Equation~\eqref{eq:mprime} therefore solves both independent Einstein equations.
\par\endgroup

\section{Exact mass function and asymptotic geometry}\label{sec:exact}
Imposing $m(\infty)=M$ gives the exact radial representation
\begin{equation}\label{eq:massintegral}
 m(r)=M-\frac{q^2}{2}\int_r^\infty
 \frac{s^2\ee^{-\gamma r_0^4/(s^4+r_0^4)}}{s^4+r_0^4}\dd s.
\end{equation}
The integral converges at infinity and at its lower endpoint even when the latter is zero. For $\Lambda=0$, $M$ is the ADM mass. A cosmological constant can be retained in the background solution, although the global horizon and stability results below are stated for $\Lambda=0$.

Define the exponentially weighted incomplete beta integral
\begin{align}
 \mathcal B_z^{(\gamma)}(a,b)
 &=\int_0^z t^{a-1}(1-t)^{b-1}\ee^{-\gamma t}\dd t\nonumber\\
 &=\sum_{n=0}^{\infty}\frac{(-\gamma)^n}{n!}B_z(a+n,b).\label{eq:weightedbeta}
\end{align}
For $a,b>0$, the series converges throughout $0\leq z\leq1$; its interchange with the integral is justified by the uniform exponential expansion and an integrable endpoint weight. Substituting $t=r_0^4/(s^4+r_0^4)$ in Eq.~\eqref{eq:massintegral} yields
\begin{equation}\label{eq:massbeta}
 m(r)=M-\frac{q^2}{8r_0}
 \mathcal B_{z(r)}^{(\gamma)}\left(\frac14,\frac34\right).
\end{equation}
The metric function is therefore
\begin{equation}\label{eq:exactmetric}
 \boxed{f(r)=1-\frac{2M}{r}-\frac{\Lambda r^2}{3}
 +\frac{q^2}{4r_0r}\mathcal B_{z(r)}^{(\gamma)}\left(\frac14,\frac34\right).}
\end{equation}
The weighted beta notation abbreviates a defined convergent integral; no special-function convention beyond Eq.~\eqref{eq:weightedbeta} is needed to evaluate the solution.

Expanding the mass equation at large $r$ and integrating with the stated boundary condition gives
\begin{align}
 m(r)={}&M-\frac{q^2}{2r}
 +\frac{(1+\gamma)\alpha q^4}{20r^5}\nonumber\\
 &-\frac{(1+2\gamma+\gamma^2/2)\alpha^2q^6}{72r^9}
 +O(r^{-13}),\label{eq:massasympt}\\
 f(r)={}&1-\frac{2M}{r}-\frac{\Lambda r^2}{3}+\frac{q^2}{r^2}
 -\frac{(1+\gamma)\alpha q^4}{10r^6}\nonumber\\
 &+\frac{(1+2\gamma+\gamma^2/2)\alpha^2q^6}{36r^{10}}
 +O(r^{-14}).\label{eq:fasympt}
\end{align}

\begin{figure}[tbp]
 \includegraphics[width=\linewidth]{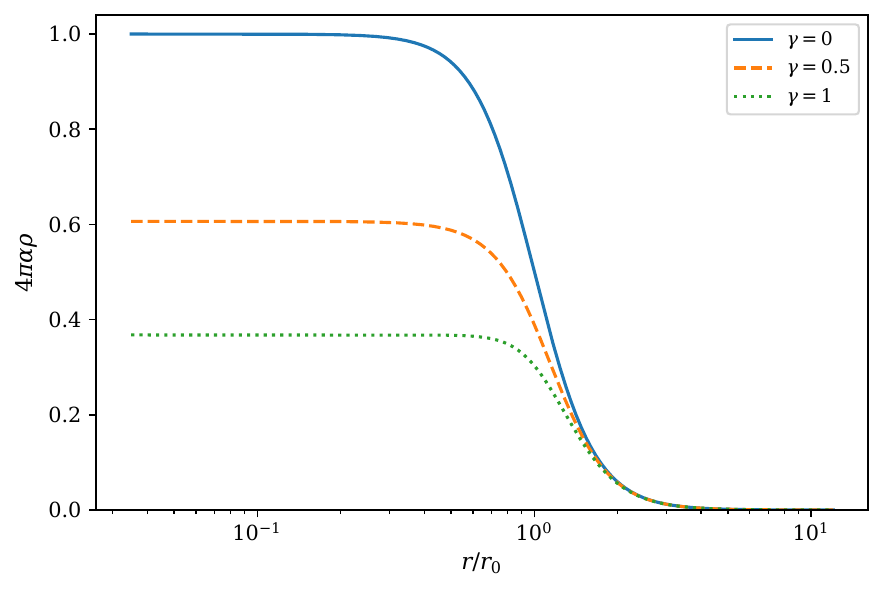}
 \caption{\rev{Dimensionless magnetic energy density $4\pi\alpha\rho=z\ee^{-\gamma z}$ versus $y=r/r_0$ for three deformations. The central value is $\ee^{-\gamma}$ and the tail falls as $y^{-4}$.}}
 \label{fig:density}
\end{figure}

Figure~\ref{fig:density} shows how increasing $\gamma$ lowers the central density while preserving the leading $y^{-4}$ tail.

The leading correction agrees with the quartic matching in Eq.~\eqref{eq:matching}. The expansion parameter is $x=r_0^4/r^4\ll1$. The central limit below follows from the exact action.

\section{Central geometry and energy inequalities}\label{sec:core}
\subsection{Mass tuning and finite-curvature core}
\begin{figure}[tbp]
 \includegraphics[width=\linewidth]{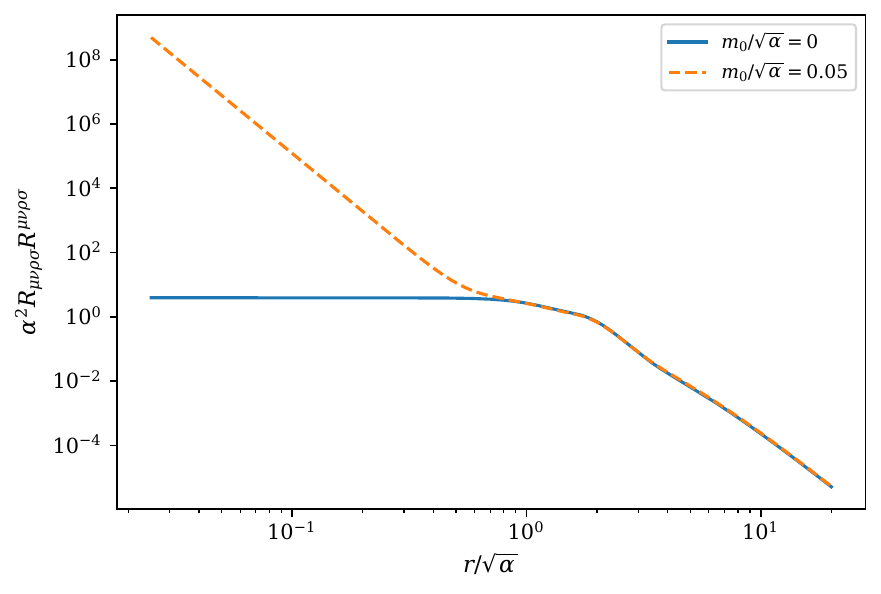}
 \caption{Kretschmann invariant for $\alpha=1$, $q=3$, and $\gamma=1/2$, comparing the mass-tuned branch $m_0=0$ with $m_0=0.05$. The central plateau is a property of the tuned metric only. The untuned solution diverges as $48m_0^2/r^6$.}
 \label{fig:curvature}
\end{figure}

The electromagnetic contribution to the mass is
\begin{equation}\label{eq:selfenergy}
 \emass=\int_0^\infty m'(r)\dd r
 =\frac{\pi\sqrt2\,q^2}{8r_0}
 {}_1F_1\left(\frac14;1;-\gamma\right),
\end{equation}
where we used $B(1/4,3/4)=\pi\sqrt2$. The integration constant at the center is
\begin{equation}
 m_0=M-\emass.
\end{equation}
Expanding in $r^4/r_0^4$ gives
\begin{align}
 m(r)&=m_0+\frac{\ee^{-\gamma}}{3\alpha}r^3
 +\frac{\ee^{-\gamma}(\gamma-1)}{7\alpha r_0^4}r^7
 +O(r^{11}),\label{eq:mcore}\\
 f(r)&=1-\frac{2m_0}{r}-\frac{\Lambda_c}{3}r^2
 +\frac{2\ee^{-\gamma}(1-\gamma)}{7\alpha r_0^4}r^6
 +O(r^{10}),\label{eq:fcore}\\
 \Lambda_c&=\Lambda+\frac{2\ee^{-\gamma}}{\alpha}.
\end{align}
The necessary and sufficient mass condition for a finite-curvature center in this family is
\begin{equation}\label{eq:regularmass}
 \boxed{M=\emass.}
\end{equation}
For $\Lambda=0$, the limiting geometry is de Sitter. In particular,
\begin{equation}\label{eq:corecurvature}
 R\to4\Lambda_c,\quad R_{\mu\nu}R^{\mu\nu}\to4\Lambda_c^2,
 \quad\mathscr K\to\frac83\Lambda_c^2,
\end{equation}
where $\mathscr K=R_{\mu\nu\rho\sigma}R^{\mu\nu\rho\sigma}$. The $r^6$ correction vanishes at $\gamma=1$, but this does not alter the central curvature limits. If $m_0\ne0$, the leading behavior instead is $\mathscr K\sim48m_0^2/r^6$. Figure~\ref{fig:curvature} shows how a finite offset from Eq.~\eqref{eq:regularmass} restores the divergence.

\begingroup\color{RevisionOrange}
The finite-curvature extension has a divergent magnetic invariant $q^2/(2r^4)$. The flux is $4\pi q$ on every sphere surrounding the center, whereas the Bianchi identity and Stokes' theorem give zero flux on a small sphere bounding a ball on which the two-form is smooth and source-free. Thus the monopole remains singular even on the horizonless, curvature-regular branch.
\par\endgroup

\begingroup\color{RevisionOrange}
The Maxwell limit is nonuniform across solution families. At fixed $M,q$ and $r>0$, sending $\alpha$ to zero in the full family recovers Reissner--Nordstr\"om for $\Lambda=0$. The mass-tuned family instead has $\emass\propto|q|^{3/2}\alpha^{-1/4}$ at fixed $\gamma$, so this limit sends the mass to infinity at fixed nonzero charge.
\par\endgroup

\subsection{Energy conditions}
Direct substitution in Eq.~\eqref{eq:pressures} yields
\begin{equation}\label{eq:ptratio}
 \frac{p_t}{\rho}=\frac{1-2\gamma x-x^2}{(1+x)^2},\qquad p_r=-\rho.
\end{equation}
The combinations entering the energy conditions are
\begin{align}
 \rho+p_t&=2\rho\frac{1+(1-\gamma)x}{(1+x)^2},\label{eq:NEC}\\
 \rho-p_t&=2\rho\frac{x(1+\gamma+x)}{(1+x)^2}.\label{eq:DEC}
\end{align}
Both are nonnegative in Eq.~\eqref{eq:range}, and $\rho>0$ for $r>0$. Thus the electromagnetic null, weak, and dominant energy conditions hold at every nonzero radius. The strong condition additionally requires $2p_t\geq0$, or
\begin{equation}\label{eq:SEC}
 x\leq\sqrt{1+\gamma^2}-\gamma.
\end{equation}
\begingroup\color{RevisionOrange}
The strong condition fails near the core, where the electromagnetic stress approaches a cosmological-constant form. These inequalities concern the material stress tensor with $\Lambda$ on the geometric side of the field equations. The conservation equation is
\par\endgroup
\begin{equation}
 p_r'+\frac{f'}{2f}(\rho+p_r)+\frac{2}{r}(p_r-p_t)=0
\end{equation}
is identically satisfied; its apparent division by $f$ is harmless because $\rho+p_r=0$.

\section{Horizon structure of the curvature-regular family}\label{sec:horizons}
We now set $\Lambda=0$ and impose Eq.~\eqref{eq:regularmass}. Introduce
\begin{equation}\label{eq:dimensionless}
 y=\frac r{r_0},\qquad\lambda=\frac{q^2}{r_0^2}
 =\frac{\sqrt2|q|}{\sqrt\alpha},
\end{equation}
and
\begin{equation}\label{eq:I}
 I_\gamma(y)=\int_0^y h_\gamma(u)\dd u,\qquad
 h_\gamma(y)=\frac{y^2}{1+y^4}\ee^{-\gamma/(1+y^4)}.
\end{equation}
The metric reduces to
\begin{equation}\label{eq:fregular}
 f_{\rm reg}(y)=1-\lambda\frac{I_\gamma(y)}y.
\end{equation}
This form isolates the deformation of the radial profile from its overall gravitational strength.

\begin{figure}[tbp]
 \includegraphics[width=\linewidth]{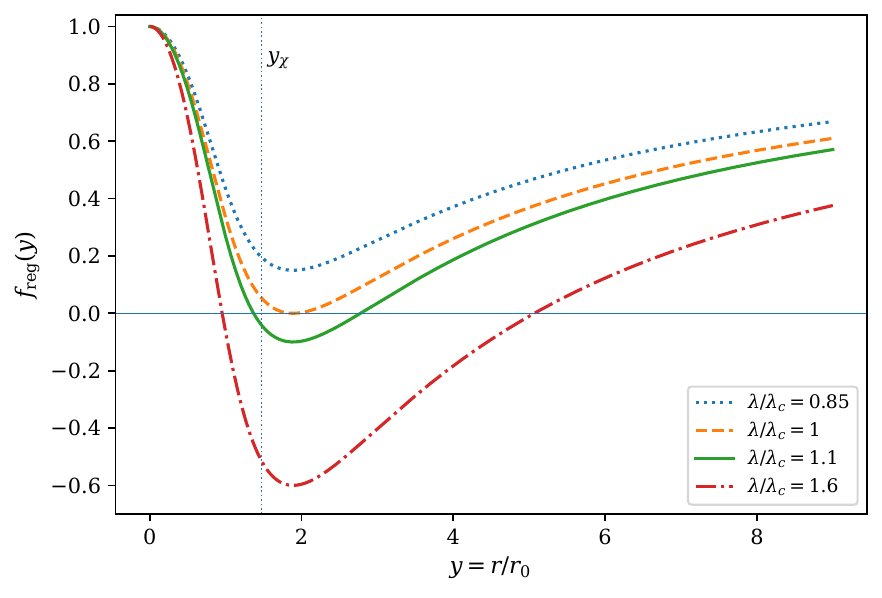}
 \caption{\rev{Horizon formation at $\gamma=1/2$ as $\lambda/\lambda_c$ increases. The unique minimum touches zero at extremality and then produces two horizons. The vertical marker locates the electromagnetic characteristic degeneracy.}}
 \label{fig:horizons}
\end{figure}

Define $D_\gamma(y)=yh_\gamma(y)-I_\gamma(y)$. Since
\begin{equation}\label{eq:hprime}
 h_\gamma'(y)=\frac{2h_\gamma(y)}{y(1+y^4)^2}
 \left(1+2\gamma y^4-y^8\right),
\end{equation}
$h_\gamma$ has one maximum, at
\begin{equation}\label{eq:ym}
 y_m=\left(\gamma+\sqrt{1+\gamma^2}\right)^{1/4}.
\end{equation}
Furthermore, $D_\gamma'=yh_\gamma'$, $D_\gamma\sim2\ee^{-\gamma}y^3/3>0$ near zero, and $D_\gamma\to-I_\gamma(\infty)<0$ at infinity. Thus $D_\gamma$ has exactly one positive zero $y_e>y_m$. Because $f_{{\rm reg},y}=-\lambda D_\gamma/y^2$, the metric has one minimum. The extremal condition is
\begin{equation}\label{eq:critical}
 y_e h_\gamma(y_e)=I_\gamma(y_e),\qquad
 \lambda_c(\gamma)=\frac{y_e}{I_\gamma(y_e)}.
\end{equation}
Consequently, $\lambda<\lambda_c$ gives no horizon, $\lambda=\lambda_c$ gives a double horizon, and $\lambda>\lambda_c$ gives two horizons, with $y_-<y_e<y_+$. No further positive-radius horizons occur in this restricted family. Figure~\ref{fig:horizons} illustrates the transition.

At fixed $y$, $I_\gamma$ decreases when $\gamma$ increases. Hence $\max_y(I_\gamma/y)$ decreases and the required $\lambda_c$ increases. A stronger monotonicity needed below follows by differentiating $D_\gamma$ at its zero:
\begin{align}
 \left.\partial_\gamma D_\gamma\right|_{y_e}
 =\int_0^{y_e}h_\gamma(u)
 \left[\frac1{1+u^4}-\frac1{1+y_e^4}\right]\dd u>0.\label{eq:Dgamma}
\end{align}
Since $\partial_yD_\gamma(y_e)=y_eh_\gamma'(y_e)<0$, implicit differentiation gives $\dd y_e/\dd\gamma>0$.

For $\lambda=\lambda_c(1+\epsilon)$ with $\epsilon>0$ small,
\begin{equation}\label{eq:nearextreme}
 y_\pm=y_e\pm\sqrt{\frac{2\epsilon}{f_{yy,e}}}+O(\epsilon),\qquad
 f_{yy,e}=-\frac{\lambda_c h_\gamma'(y_e)}{y_e}>0.
\end{equation}
Here $f_{yy,e}$ is evaluated on the extremal metric. Its near-horizon geometry is $\mathrm{AdS}_2\times S^2$, with
\begin{equation}
 L_2^2=\frac{2r_0^2}{f_{yy,e}},\qquad R_{S^2}=r_0y_e.
\end{equation}
\begingroup\color{RevisionOrange}
The horizon bound $y_+\geq y_e>y_m$ also guarantees the strong energy condition~\eqref{eq:SEC} throughout the exterior.
\par\endgroup

\begin{table}[t]
\caption{Dimensionless thresholds for the curvature-regular, asymptotically flat family. The characteristic radius $y_\chi$ is defined in Sec.~\ref{sec:characteristics}; $|q|_c/\sqrt\alpha=\lambda_c/\sqrt2$.}
\label{tab:thresholds}
\begin{ruledtabular}
\begin{tabular}{ccccc}
$\gamma$&$y_\chi$&$y_e$&$\lambda_c$&$|q|_c/\sqrt\alpha$\\
\hline
0&1.316074&1.678736&3.172997&2.243648\\
0.25&1.397476&1.784002&3.576305&2.528829\\
0.50&1.474729&1.888474&3.989521&2.821018\\
0.75&1.546070&1.990441&4.407883&3.116844\\
1&1.611357&2.088800&4.827291&3.413410
\end{tabular}
\end{ruledtabular}
\end{table}

\begingroup\color{RevisionOrange}
\subsection{Horizon motion at fixed mass and charge}
\label{sec:fixed_mq}
The threshold $\lambda_c(\gamma)$ compares geometries in the dimensionless coordinate $y$. A different comparison fixes the asymptotic observables $M,q$ while retuning $\alpha$ to keep the center curvature-regular. Define $Q=|q|/M$. The regularity condition gives
\begin{equation}
 \frac{\alpha}{M^2}=\frac{Q^6 I_\gamma(\infty)^4}{8}.
\end{equation}
Let $\mu_j$ be the $j$th moment of the normalized weight
$t^{-3/4}(1-t)^{-1/4}\ee^{-\gamma t}$ on $(0,1)$. Then $\partial_\gamma\ln\alpha=-4\mu_1$. Integrating the derivative of $t^{1/4}(1-t)^{3/4}\ee^{-\gamma t}$ over that interval gives $(1+\gamma)\mu_1=1/4+\gamma\mu_2$.

At fixed areal radius set $z=\alpha\cF/(1+\alpha\cF)$ and $W=(1-z)\ee^{-\gamma z}$, so $m'=q^2W/(2r^2)$. Differentiating along the constrained family gives
\begin{equation}\label{eq:fixed_mq_redistribution}
 \left.\frac{\dd\ln W}{\dd\gamma}\right|_{M,q,r}
 =4\gamma z(\mu_2-\mu_1 z).
\end{equation}
For $\gamma>0$ the derivative of $m'$ is negative at small radius and positive at large radius, with one sign change at $z=\mu_2/\mu_1$. Its integral over all radii is zero because $\int_0^\infty m'\dd r=M$ is fixed. For any $r>0$ the integral of this derivative from $r$ to infinity is positive: outside the sign-change radius the integrand is positive, and inside it the tail integral equals minus the negative central integral. Therefore
\begin{equation}\label{eq:fixed_mq_lapse}
 \left.\partial_\gamma f(r)\right|_{M,q}>0
 \qquad (r>0,\quad 0<\gamma\leq1).
\end{equation}
The derivative vanishes at $\gamma=0$. Thus increasing $\gamma$ at fixed $M,q$ moves the inner horizon out and the outer horizon in whenever the two roots are simple. The event-horizon area and entropy decrease along this sequence of regular solutions in different theories.

This effect also fixes the direction of the extremal charge shift. At the lapse minimum, $f$ is stationary in $y$ and $\lambda=4/[Q^2 I_\gamma(\infty)^2]$, so $\partial_Q f=2/Q$ at extremality in ADM-mass units. Consequently $\dd Q_{\max}/\dd\gamma=-(Q_{\max}/2)\partial_\gamma f<0$ for $\gamma>0$. A fixed-$Q$ family that crosses extremality as $\gamma$ increases therefore loses its two horizons. For the fiducial $Q=0.9796868$, $r_+/M$ decreases from $1.2171047$ at $\gamma=0$ to $1.2151672$ at $\gamma=1$, and $Q_{\max}$ decreases from $1.0108583$ to $1.0093259$ over that interval.
\par\endgroup

\section{Electromagnetic characteristics and exterior admissibility}\label{sec:characteristics}
\subsection{Quadratic response derived from the action}
The derivatives of the magnetic Lagrangian are
\begin{align}
 \ell_{\cF}&=-\ee^{-\gamma x/(1+x)}\frac{A(x)}{(1+x)^3},\label{eq:LF}\\
 \ell_{\cF\cF}&=\alpha\ee^{-\gamma x/(1+x)}\frac{B(x)}{(1+x)^5},\label{eq:LFF}\\
 A(x)&=1+(1-\gamma)x,\nonumber\\
 B(x)&=2(1+\gamma)+(4-\gamma^2)x+2(1-\gamma)x^2.\nonumber
\end{align}
For Eq.~\eqref{eq:range}, $K\equiv-\ell_{\cF}>0$ and $\ell_{\cF\cF}>0$ at finite $r>0$. The second-invariant derivative is
\begin{equation}\label{eq:LGG}
 \cL_{\cG\cG}\big|_{\cG=0}=\frac{2\eta}{1+\delta x},\qquad
 \cL_{\cF\cG}\big|_{\cG=0}=0.
\end{equation}

To obtain the characteristic speeds without relying on an effective-metric sign convention, use a local orthonormal frame with background magnetic field $\bm B_0$ along the longitudinal direction. Let $\bm e,\bm b$ be small electromagnetic disturbances, and $B_0^2=2\cF$. To second order,
\begin{align}
 \delta\cF&=B_0b_\parallel+\tfrac12(b^2-e^2),\nonumber\\
 \delta\cG&=\pm B_0e_\parallel+O(\bm e\bm b).
\end{align}
The sign of the last expression is immaterial for the parity-even action. Its quadratic part is
\begin{align}
 \cL^{(2)}=\frac12\big[&K e_\perp^2+(K+B_0^2\cL_{\cG\cG})e_\parallel^2
 -K b_\perp^2\nonumber\\
 &-(K-B_0^2\ell_{\cF\cF})b_\parallel^2\big].\label{eq:quadratic}
\end{align}
A positive overall factor from the action does not change the characteristic equations. The electric and inverse-magnetic response matrices are diagonal, with eigenvalues
\begin{align}
 \bm\varepsilon&=\operatorname{diag}(K,K,K+2\cF\cL_{\cG\cG}),\nonumber\\
 \bm\mu^{-1}&=\operatorname{diag}(K,K,K-2\cF\ell_{\cF\cF}).\label{eq:response}
\end{align}
For a wave vector $\bm k=(k_\perp,0,k_\parallel)$, the electric-field principal matrix is $[\bm k\times]\bm\mu^{-1}[\bm k\times]+\omega^2\bm\varepsilon$. Put $C=K-2\cF\ell_{\cF\cF}$ and $D=K+2\cF\cL_{\cG\cG}$. Its determinant factors as
\begin{align}
 \det\mathsf M={}&K\omega^2
 \left[K(\omega^2-k_\parallel^2)-Ck_\perp^2\right]\nonumber\\
 &\times\left[D(\omega^2-k_\parallel^2)-Kk_\perp^2\right].\label{eq:fresnel}
\end{align}
The factor $\omega^2$ belongs to the constraint sector. The two propagating factors give the dispersion relations
\begin{equation}\label{eq:dispersion}
 \omega^2=k_\parallel^2+c_\sigma^2 k_\perp^2,
\end{equation}
where
\begin{align}
 c_1^2&=1+\frac{2\cF\ell_{\cF\cF}}{\ell_{\cF}}
 =\frac{P_\gamma(x)}{(1+x)^2A(x)},\label{eq:c1}\\
 c_2^2&=\frac{K}{K+2\cF\cL_{\cG\cG}},\label{eq:c2}\\
 P_\gamma(x)&=1-(1+5\gamma)x+(2\gamma^2-2\gamma-5)x^2\nonumber\\
 &\hspace{2.7cm}-3(1-\gamma)x^3.\label{eq:P}
\end{align}
At $\eta=0$, the second polarization is ordinary, $c_2^2=1$. Nonzero $\eta$ changes its cone without changing the background.

\begingroup\color{RevisionOrange}
The quantities $c_\sigma$ are the transverse speeds. At arbitrary propagation angle, Eq.~\eqref{eq:dispersion} gives the squared group speed
\par\endgroup
\begin{equation}\label{eq:group}
 |\bm v_{g,\sigma}|^2=
 \frac{k_\parallel^2+c_\sigma^4k_\perp^2}
 {k_\parallel^2+c_\sigma^2k_\perp^2}\leq1
 \quad\text{if }0<c_\sigma^2\leq1.
\end{equation}
\begingroup\color{RevisionOrange}
In this range the physical rays are subluminal. At nonzero $k_\perp$ the corresponding wave covectors are spacelike with respect to the background metric if $c_\sigma^2<1$~\cite{dePaula2025}.
\par\endgroup

\subsection{Unique characteristic degeneracy}
Every nonconstant coefficient of $P_\gamma$ is nonpositive, with strictly negative linear and quadratic coefficients. Therefore $P_\gamma$ decreases strictly on $x>0$, starts at one, and has exactly one positive root $x_\chi$. Define
\begin{equation}\label{eq:rchi}
 y_\chi=x_\chi^{-1/4},\qquad r_\chi=r_0y_\chi.
\end{equation}
The endpoint roots are
\begin{equation}\label{eq:xchiends}
 x_\chi(0)=\frac13,\qquad
 x_\chi(1)=\frac{\sqrt{14}-3}{5}.
\end{equation}

\begin{figure}[tbp]
 \includegraphics[width=\linewidth]{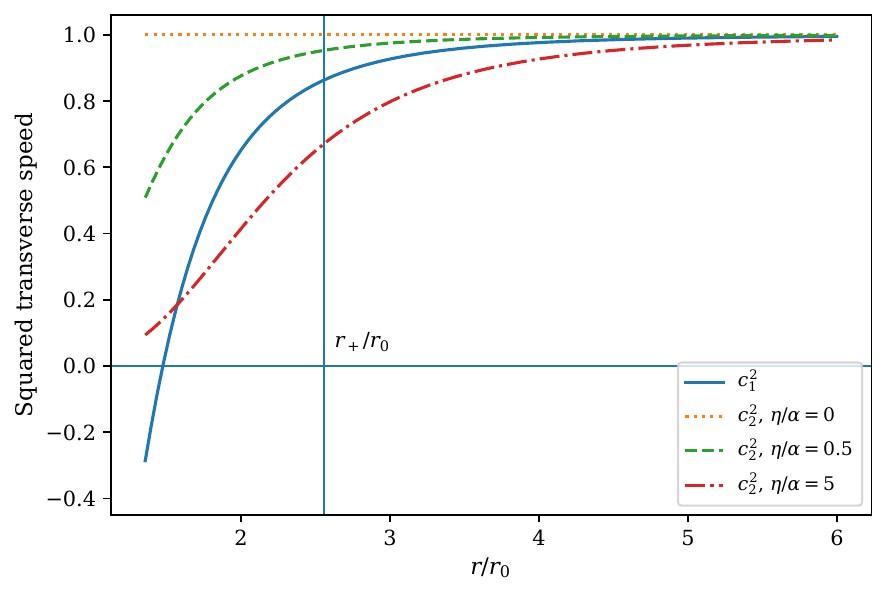}
 \caption{Local squared transverse characteristic speeds for the example $\alpha=1$, $q=3$, $\gamma=1/2$. The first polarization crosses zero at $r_\chi$, whereas the second remains positive for the displayed $\eta/\alpha$ values with $\delta=1$. Both are positive and at most unity outside the marked outer horizon. }
 \label{fig:speeds}
\end{figure}

For the fiducial solution, Fig.~\ref{fig:speeds} shows $c_1^2$ crossing zero at $r_\chi$, while $c_2^2$ stays positive for the couplings shown.

For $r>r_\chi$, the response eigenvalues are positive and $0<c_\sigma^2\leq1$. At $r=r_\chi$ the longitudinal inverse permeability vanishes, and for $r<r_\chi$ sufficiently transverse disturbances have imaginary frequencies in local metric time. Thus the electromagnetic and metric sectors lose their common causal evolution there. The $\cG^2$ term changes the other eigenvalue. The interior value of $c_1^2$ tends to $-3$ for $0\leq\gamma<1$ and to $-5$ at $\gamma=1$.

Up to smooth nonzero conformal factors in the admissible domain, the optical line elements are
\begin{equation}\label{eq:opticalmetric}
 \dd s_\sigma^2=-f\dd t^2+\frac{\dd r^2}{f}
 +\frac{r^2}{c_\sigma^2}\dd\Omega^2.
\end{equation}
\begingroup\color{RevisionOrange}
With $v=t+\int\dd r/f$, the first two terms are $-f\dd v^2+2\dd v\dd r$, which are regular at a metric horizon. The angular part is regular there when $c_\sigma^2$ is finite and positive. The necessary and sufficient response-positivity condition on and outside the outer horizon of this magnetic background is
\par\endgroup
\begin{equation}\label{eq:exteriorcondition}
 \boxed{r_+>r_\chi.}
\end{equation}

\subsection{Uniform ordering on the regular black-hole branch}\label{sec:ordering}
The examples in Table~\ref{tab:thresholds} suggest a stronger result than Eq.~\eqref{eq:exteriorcondition}: every curvature-regular black hole in the chosen asymptotically flat family satisfies it. We now prove the required ordering.

The positive root obeys $0<x_\chi\leq1/3$. On this interval,
\begin{equation}
 \partial_\gamma P_\gamma=-5x+(4\gamma-2)x^2+3x^3<0.
\end{equation}
Since $\partial_xP_\gamma<0$, $x_\chi$ decreases with $\gamma$ and $y_\chi$ increases. Its maximum is
\begin{equation}
 y_\chi(1)=\left(\frac{5}{\sqrt{14}-3}\right)^{1/4}
 <\frac{13}{8}.
\end{equation}
Equation~\eqref{eq:Dgamma} proves that $y_e$ also increases with $\gamma$. The explicit rational-model integral in Appendix~\ref{app:ordering} establishes $D_0(13/8)>0$ and therefore $y_e(0)>13/8$. Combining these results gives
\begin{equation}\label{eq:ordering}
 \boxed{y_\chi(\gamma)<\frac{13}{8}<y_e(0)
 \leq y_e(\gamma)\leq y_+.}
\end{equation}
Thus the characteristic degeneracy is hidden behind the outer horizon for every regular black hole, including the limiting extremal background at the level of local characteristic regularity.

\begin{figure}[tbp]
 \includegraphics[width=\linewidth]{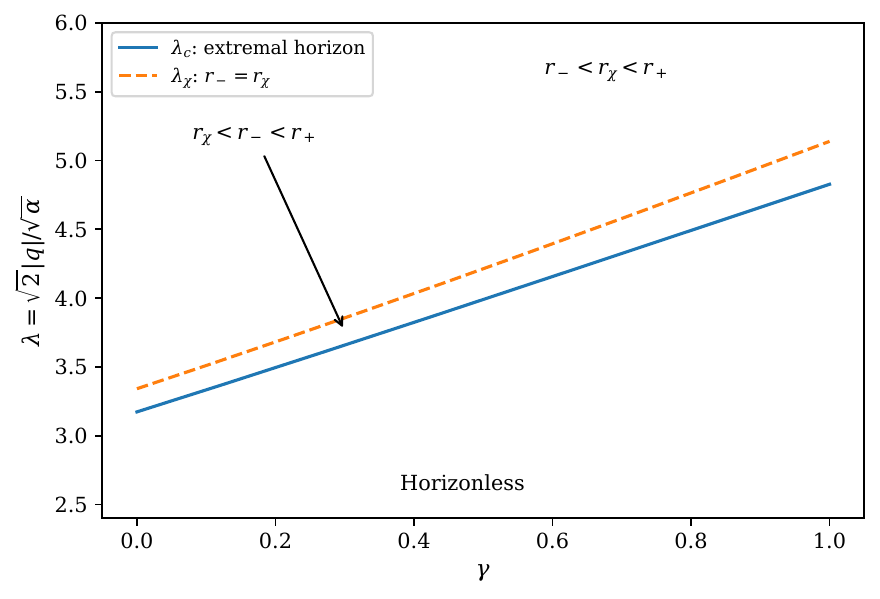}
 \caption{Regular-branch horizon diagram. The lower curve is the extremal threshold $\lambda_c$; the upper curve is $\lambda_\chi$, where the characteristic-degeneracy radius crosses the inner horizon. Every black-hole region has $r_\chi<r_+$. The horizonless region exposes the characteristic pathology.}
 \label{fig:phase}
\end{figure}

The inner horizon has a separate crossing. Define
\begin{equation}\label{eq:lambda_chi}
 \lambda_\chi(\gamma)=\frac{y_\chi}{I_\gamma(y_\chi)}
 >\lambda_c(\gamma).
\end{equation}
Because $y_\chi<y_e$, this is where the inner horizon equals the characteristic radius. The ordering is
\begin{align}
 \lambda_c<\lambda<\lambda_\chi &: \quad r_\chi<r_-<r_+,\nonumber\\
 \lambda=\lambda_\chi &: \quad r_\chi=r_-<r_+,\nonumber\\
 \lambda>\lambda_\chi &: \quad r_-<r_\chi<r_+.\label{eq:phaseordering}
\end{align}
\begingroup\color{RevisionOrange}
Figure~\ref{fig:phase} shows the two interior orderings and the horizonless region, in which the characteristic degeneracy is exposed.
\par\endgroup

\subsection{\rev{Saturation and the interior characteristic degeneracy}}
The interior failure has a simple one-invariant explanation consistent with broader restrictions on regular causal NED geometries \cite{Bronnikov2022,RussoTownsend2026}. Suppose that $\ell$ approached a finite limit as $\cF\to\infty$, while $K=-\ell_{\cF}>0$ and $c_1^2=1+2\cF K'/K>0$ held at all sufficiently large positive $\cF$. Then
\begin{equation}
 \frac{\dd}{\dd\cF}\big(\sqrt{\cF}K\big)>0,
\end{equation}
\begingroup\color{RevisionOrange}
which gives $K(\cF)\geq\sqrt{\cF_*}K(\cF_*)/\sqrt{\cF}$ for $\cF>\cF_*$. Integrating $\ell_{\cF}=-K$ forces $\ell$ to diverge negatively at least as $\sqrt{\cF}$, contradicting saturation. In our model $K$ stays positive at every finite $\cF$ and $c_1^2$ crosses zero at $x_\chi$.
\par\endgroup

\section{Coupled exterior mode stability}\label{sec:stability}
The positivity of Eq.~\eqref{eq:response} controls the principal electromagnetic dynamics. To address finite-wavelength coupled perturbations, we use the established sufficient magnetic stability conditions of Refs.~\cite{MorenoSarbach2003,Nomura2020}. For a nonextremal asymptotically flat exterior, let $\widehat L$ denote the material function in an action written as $\int\sqrt{-g}[R/(16\pi)-\widehat L]$. A sufficient criterion is
\begin{align}
 \widehat L(\cF,0)&>0,\qquad\widehat L_{\cF}>0,\nonumber\\
 1-2\cF\frac{\widehat L_{\cG\cG}}{\widehat L_{\cF}}&>0,\label{eq:criterion}\\
 0<f\left(1+2\cF\frac{\widehat L_{\cF\cF}}{\widehat L_{\cF}}\right)&<3.\nonumber
\end{align}
\begingroup\color{RevisionOrange}
Nomura et al. give these conditions in Eqs.~(4.8)--(4.11) of Ref.~\cite{Nomura2020}. They ensure positivity in the two coupled radiative parity sectors, including the corresponding electromagnetic dipoles.
\par\endgroup

For the present action, $\widehat L=-\cL/(4\pi)$. The first three expressions become
\begin{equation}\label{eq:mappedstability}
 -\frac{\ell}{4\pi}>0,\qquad \frac K{4\pi}>0,\qquad
 1+\frac{2\cF\cL_{\cG\cG}}K>0.
\end{equation}
The last expression in Eq.~\eqref{eq:criterion} is exactly $fc_1^2$. At a horizon $m(r_+)=r_+/2>0$; because $m'>0$, $m(r)>0$ everywhere outside it. In an asymptotically flat domain of outer communication,
\begin{equation}
 0<f=1-\frac{2m(r)}r<1.
\end{equation}
Thus, whenever $r_+>r_\chi$,
\begin{equation}\label{eq:stabilitybound}
 0<fc_1^2<1<3.
\end{equation}
No numerical tuning of $\eta$ or $\delta$ is required. Equations~\eqref{eq:mappedstability} and \eqref{eq:stabilitybound} establish the sufficient criterion for all finite $\eta,\delta\geq0$.

\begingroup\color{RevisionOrange}
Every nonextremal asymptotically flat magnetic black hole in the family with $r_+>r_\chi$ satisfies this sufficient criterion. By Eq.~\eqref{eq:ordering}, this includes the full nonextremal regular branch. The result excludes exponentially growing finite-energy radiative modes with physical exterior boundary conditions. At fixed charges the monopole sector consists of constrained variations of background parameters. Extremal-horizon derivative stability is a separate problem~\cite{Aretakis2011}.
\par\endgroup

As a separate check on the mechanism that motivated the construction, the regular family has $f'>0$ outside its unique minimum. Since $r_+\geq r_0y_e$, the minimally coupled massless scalar potential
\begin{equation}\label{eq:scalarpotential}
 V_j(r)=f\left[\frac{j(j+1)}{r^2}+\frac{f'}r\right]
\end{equation}
\begingroup\color{RevisionOrange}
is nonnegative for every $j\geq0$ because both terms in the bracket are nonnegative in the exterior.
\par\endgroup

\section{Optical capture at fixed spacetime geometry}\label{sec:optics}
\subsection{Circular rays and polarization-dependent capture}
For the representative optical metric in Eq.~\eqref{eq:opticalmetric}, equatorial null rays have conserved quantities
\begin{equation}
 E=f\dot t,\qquad J=\frac{r^2}{c_\sigma^2}\dot\varphi,
\end{equation}
and radial equation
\begin{equation}\label{eq:radialray}
 \dot r^2+J^2U_\sigma(r)=E^2,\qquad
 U_\sigma(r)=\frac{f(r)c_\sigma^2(r)}{r^2}.
\end{equation}
Conformal changes preserve the unparametrized rays. A circular ray in the admissible exterior satisfies
\begin{equation}\label{eq:lightconditions}
 U_\sigma'(r_c)=0,
\end{equation}
and is radially unstable or stable according as $U_\sigma''(r_c)<0$ or $>0$. For a single exterior maximum separating capture from escape,
\begin{equation}\label{eq:bc}
 b_{c,\sigma}\equiv\left.\frac JE\right|_c
 =\frac{1}{\sqrt{U_\sigma(r_c)}}.
\end{equation}
\begingroup\color{RevisionOrange}
Both cones approach the Maxwell cone at infinity, where the impact parameter is the screen radius for the capture edge.
\par\endgroup

\begingroup\color{RevisionOrange}
Varying the action couplings $\eta$ and $\delta$ at fixed $M,q,\alpha,\gamma$ gives isometric magnetic solutions. Curvature, horizons, thermodynamics, and neutral conservative trajectories are the same across this family of theories. The second polarization changes through $c_2^2$.
\par\endgroup

In this section write $e=\eta/\alpha$. Along a smooth branch of nondegenerate second-polarization maxima, differentiating the extremal value of $U_2$ eliminates the derivative of $r_c$, because $U_2'(r_c)=0$. Equations~\eqref{eq:c2} and \eqref{eq:LGG} then give
\begin{equation}\label{eq:monotoniccapture}
 \frac{\partial\ln b_{c,2}}{\partial e}
 =\frac{2x_c}{(1+\delta x_c)K(x_c)+4e x_c}>0.
\end{equation}
\begingroup\color{RevisionOrange}
The derivative gives the local response along each smooth branch. Section~\ref{sec:equalcapture} uses the global capture threshold, allowing competing maxima.
\par\endgroup

\begin{figure}[tbp]
 \includegraphics[width=\linewidth]{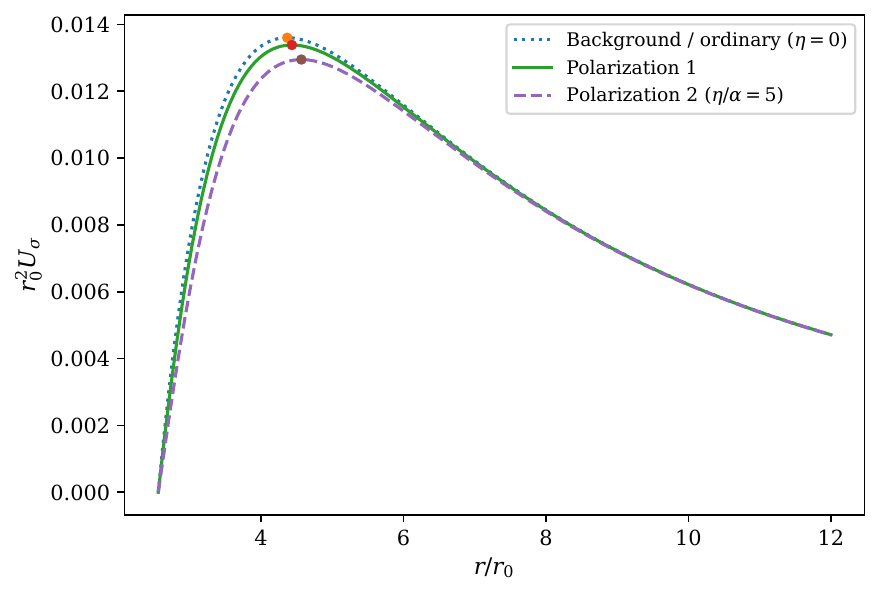}
 \caption{Exterior optical potentials $r_0^2U_\sigma$ for the regular example $\alpha=1$, $q=3$, $\gamma=1/2$. The ordinary branch has $\eta=0$; the deformed second branch has $\eta/\alpha=5$, $\delta=1$. The first branch is unaffected by either second-invariant coupling. Each displayed extremum is a maximum. }
 \label{fig:opticalpotential}
\end{figure}
\begin{figure}[tbp]
 \includegraphics[width=\linewidth]{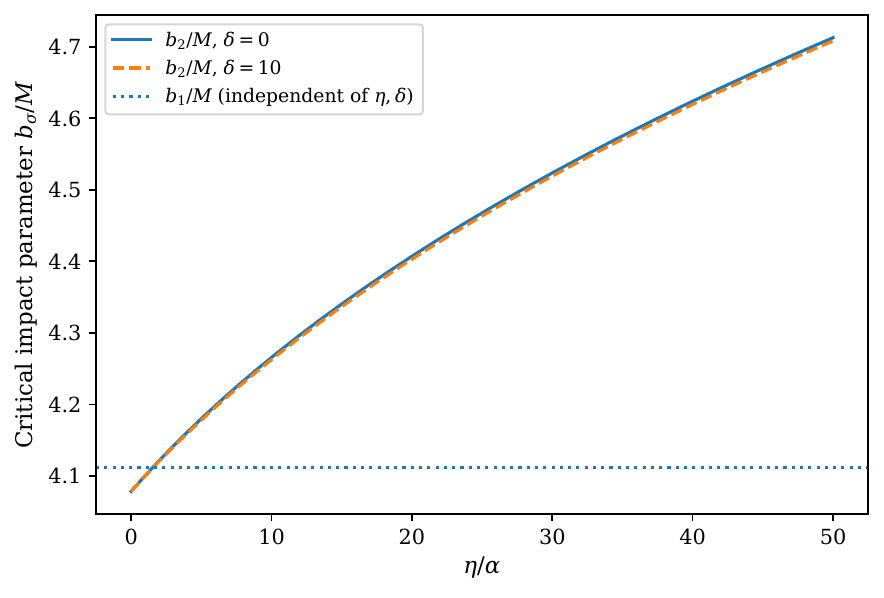}
 \caption{Second-polarization capture impact parameter at fixed $M,q,\alpha,\gamma$ for two values of $\delta$. The first-polarization value is shown for comparison. All curves describe the same magnetic spacetime and different second-invariant responses. The monotonic increase follows from Eq.~\eqref{eq:monotoniccapture}.}
 \label{fig:splitting}
\end{figure}

\subsection{\rev{Weak-field expansion of the polarization splitting}}
Expanding the two cone factors at small $x$ gives
\begin{align}
 c_1^2&=1-4(1+\gamma)x+(4+8\gamma-2\gamma^2)x^2
 +O(x^3),\label{eq:c1series}\\
 c_2^2&=1-4e x+\left[16e^2-8e(1+\gamma)+4\delta e\right]x^2
 +O(x^3).\label{eq:c2series}
\end{align}
Choosing $e=1+\gamma$ makes the first nonlinear terms equal, but
\begin{equation}\label{eq:splittingseries}
 c_2^2-c_1^2=
 \left[4+8\gamma+10\gamma^2+4\delta(1+\gamma)\right]x^2
 +O(x^3).
\end{equation}

The leading nonlinear coefficients coincide at $e=1+\gamma$. The positive quadratic coefficient in Eq.~\eqref{eq:splittingseries} gives the first residual splitting at that coupling.

At fixed geometry, Fig.~\ref{fig:splitting} shows that $b_{c,2}$ increases with $e$ for both displayed values of $\delta$.

\subsection{Numerical example and finite search}
For $\alpha=1$, $\gamma=1/2$, $q=3$, and $M=\emass$, we obtain
\begin{align}
 r_0&=1.4564753151, & M&=3.0622031544,\nonumber\\
 r_-&=2.1166886164, & r_+&=3.7248265270,\nonumber\\
 r_\chi&=2.1479069383, &c_1^2(r_+)&=0.8637278660.
 \label{eq:example}
\end{align}
In particular, $r_-<r_\chi<r_+$. Table~\ref{tab:rings} and Fig.~\ref{fig:opticalpotential} report the optical maxima. Positive $\eta$ can increase the second-polarization capture radius past the fixed first-polarization value without changing any background horizon.

\begin{table}[t]
\caption{Unstable optical circular rays for Eq.~\eqref{eq:example}. The second-invariant deformation does not affect the first polarization. The displayed radii use $\alpha=1$; the impact parameters are normalized by the common mass.}
\label{tab:rings}
\begin{ruledtabular}
\begin{tabular}{lccc}
Branch & $\eta/\alpha$ & $r_c$ & $b_c/M$\\\hline
First & any & 6.457592 & 4.111136\\
Second, ordinary & 0 & 6.361926 & 4.078237\\
Second, $\delta=1$ & 5 & 6.650502 & 4.179841
\end{tabular}
\end{ruledtabular}
\end{table}

\begingroup\color{RevisionOrange}
A finite survey tested 30 regular backgrounds with $\gamma\in\{0,0.25,0.5,0.75,1\}$ and $\lambda/\lambda_c\in\{1.01,1.1,1.5,2,5,10\}$. Both modes were tested at $e\in\{0,1,10,100\}$ and $\delta\in\{0,1,10\}$. The 720 sign-change searches each found one maximum and zero minima. The method detects sign-changing extrema on the sampled grids and can miss stationary points with tangent roots.
\par\endgroup

\begingroup\color{RevisionOrange}
\subsection{Strong and weak lensing at equal capture}
\label{sec:equalcapture}
The capture edge depends on the height of the optical potential. Its curvature and its large-radius tail instead control near-critical winding and weak bending. This distinction gives two independent tests of the second-invariant response even when the backlighting annulus of Sec.~\ref{sec:pol:backlighting} has zero width.

Let $\mathcal H_0=r^2/f$ and let $\mathcal H_*=b_{c,1}^2=\min_{r>r_+}(1/U_1)$. A ray arriving from infinity is captured for $b^2<\min(1/U_\sigma)$, even if the potential has competing maxima. The mode-2 reciprocal potential is affine in $e$:
\begin{equation}
 U_2^{-1}=\mathcal H_0\left[1+
                \frac{4e x}{(1+\delta x)K}\right].
\end{equation}
For the two capture edges to agree, this function must be at least $\mathcal H_*$ everywhere, with equality at a minimizing radius. Consequently the exact equal-capture locus is
\begin{equation}\label{eq:equalcapture-envelope}
 e_*(\delta)=\max_{r>r_+}
 \left(\frac{\mathcal H_*}{\mathcal H_0}-1\right)
 \frac{(1+\delta x)K}{4x}.
\end{equation}
The set on which the maximand is positive is bounded away from the horizon and infinity because $\mathcal H_0$ diverges at both ends. It is nonempty: at a minimizing radius of $1/U_1$ we have $\mathcal H_0=c_1^2\mathcal H_*<\mathcal H_*$. At a positive maximizer the slope of the maximand with respect to $\delta$ is strictly positive. Taking such a maximizer at the smaller of any two values of $\delta$ proves strict increase, and the maximum of affine functions is convex. For each $\delta\geq0$, $e<e_*(\delta)$ gives $b_{c,2}<b_{c,1}$ and $e>e_*(\delta)$ gives the opposite order. The construction therefore determines a unique positive matching coupling at each $\delta$, with no assumption of a single stationary branch.

For large $b$, write $c_\sigma^2=1-4k_\sigma x+O(x^2)$, where $k_1=1+\gamma$ and $k_2=e$. At the first order where the modes differ, the optical spatial metrics differ only in their angular parts. Along the unperturbed straight ray with coordinate $z_\parallel$ parallel to the incident direction and $r^2=b^2+z_\parallel^2$, the mode-dependent travel-time term is
\begin{equation}
 2k_\sigma r_0^4 b^2
 \int_{-\infty}^\infty\frac{\dd z_\parallel}{(b^2+z_\parallel^2)^3}
 =\frac{3\pi k_\sigma r_0^4}{4b^3}.
\end{equation}
The negative transverse derivative of this time gives the bending toward the center. Corrections from using the common bent trajectory instead of the straight one enter one inverse power of $b$ later. With the deflection angle positive toward the center, the fixed-background difference obeys
\begin{equation}\label{eq:weak-differential-bending}
 \lim_{b\to\infty} b^4(\hat\alpha_2-\hat\alpha_1)
 =\frac{9\pi r_0^4}{4}\big[e-(1+\gamma)\big].
\end{equation}
This limit is taken for finite $e$ and $\delta$. Thus measurements of equal capture and of the signed leading differential bending coefficient determine at most one pair $(e,\delta)$ when the background is known. The tail determines $e$, and strict monotonicity of Eq.~\eqref{eq:equalcapture-envelope} then determines $\delta$.

There is a second discriminator close to capture. At an isolated, nondegenerate maximum $r_{c,\sigma}$ that controls the outer scattering rays, linearization in asymptotic time gives $\Omega_{c,\sigma}=1/b_{c,\sigma}$ and
\begin{equation}
 \Lambda_{c,\sigma}=f(r_{c,\sigma})
 \sqrt{-\frac{U_\sigma''(r_{c,\sigma})}{2U_\sigma(r_{c,\sigma})}}.
\end{equation}
In the two-leg scattering integral, the periapsis displacement scales as $(b/b_{c,\sigma}-1)^{1/2}$. Integrating the quadratic potential near that turning point gives the standard strong-deflection logarithm~\cite{Bozza2002},
\begin{equation}\label{eq:polarized-strong-deflection}
 \hat\alpha_\sigma(b)=-\bar a_\sigma\ln(b/b_{c,\sigma}-1)+\bar b_\sigma+o(1),
 \quad \bar a_\sigma=\frac{\Omega_{c,\sigma}}{\Lambda_{c,\sigma}}.
\end{equation}
The impact-parameter offsets for successive complete turns then have asymptotic ratio $\exp(-2\pi/\bar a_\sigma)$. Equal capture gives equal $\Omega_c$ but leaves the optical curvature free to differ. In Eq.~\eqref{eq:example} the common edge is $b_c/M=4.1111363$. At $\delta=1$, $e_*=1.5108429$, and the two logarithmic coefficients are $1.3018628$ and $1.3025741$. At $\delta=10^3$, $e_*=5.4912867$ and the second coefficient becomes $1.3354194$. The full-turn offset ratio for mode 2 then exceeds that for mode 1 by $12.9\%$. The two observables can therefore distinguish the characteristic sectors even when their limiting angular radii agree. Figure~\ref{fig:equalcapture} shows this example. We verified the coefficients with derivatives of the beta-integral potential and with direct bending integrals near the scattering threshold and in the weak-field tail.

\begin{figure*}[tbp]
 \centering
 \includegraphics[width=.85\textwidth]{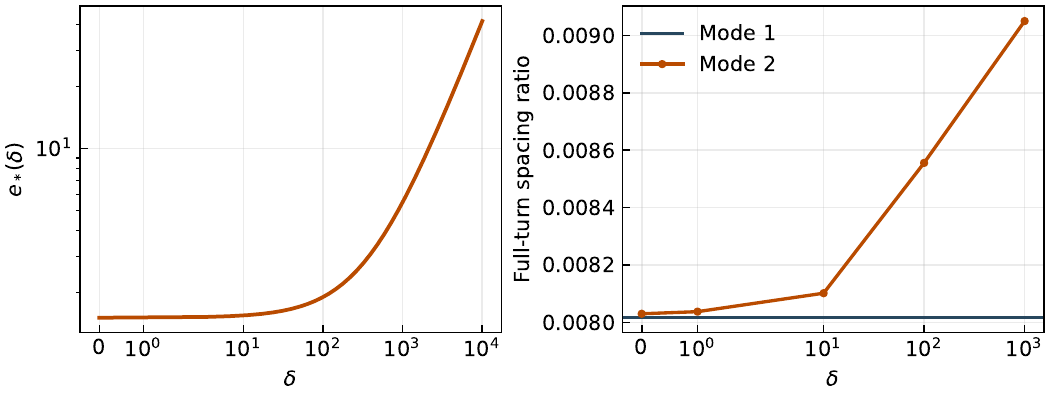}
 \caption{\rev{Lensing at the common capture edge $b_c/M=4.1111363$ of the fiducial magnetic spacetime. Left: the coupling $e_*(\delta)$ selected by Eq.~\eqref{eq:equalcapture-envelope}. Right: limiting ratio of impact-parameter offsets for rays differing by one complete turn for the same solutions. The two factors depend on the radial instability of the corresponding optical orbit.}}
 \label{fig:equalcapture}
\end{figure*}
\par\endgroup

\newcommand{\PolEqualCapture}{1.5108429}

\section{Polarized emission and electromagnetic mode separation}
\label{sec:polarization}

\subsection{Relation to the thin-disk polarization prescription}
\label{sec:pol:setting}
\begingroup\color{RevisionOrange}
We follow the equatorial-emission geometry of Refs.~\cite{NEDPOLNarayan2021,NEDPOLGelles2021,NEDPOLHuang2026}, with related covariant Maxwell transfer in Refs.~\cite{NEDPOLDexter2016,NEDPOLMoscibrodzka2018}. The intrinsic calculation uses the electromagnetic eigenvectors and the two characteristic Hamiltonians of the NED monopole. A diagonal phase-space source specifies the modal occupations. The Maxwell comparison uses an independent test field, a comoving synchrotron prescription, and parallel transport with the spacetime connection.

The calculation assumes a stationary nonbackreacting emitter, an asymptotic observer, geometric optics, and vacuum propagation between surface crossings. The image lengths are in units of the common ADM mass $M$.
\par\endgroup

\subsection{Characteristic rays and physical polarization eigenvectors}
\label{sec:pol:modes}
At a point in the exterior, let $\hat{\bm r}$ be the radial magnetic direction and write the wave covector in the local static frame as $\bm k=k_r\hat{\bm r}+k_\perp\hat{\bm t}$. The unit vector $\hat{\bm N}=\hat{\bm r}\times\hat{\bm t}$ is normal to the ray plane. Define
\begin{equation}
 K=-\ell_{\cF},\qquad
 C=K-2\cF\ell_{\cF\cF},\qquad
 D=K+2\cF\cL_{\cG\cG}.
 \label{eq:pol:KCD}
\end{equation}
In the ordered basis $(\hat{\bm t},\hat{\bm N},\hat{\bm r})$, the electric and inverse-magnetic response matrices are
\begin{equation}
 \bm\varepsilon=\operatorname{diag}(K,K,D),\qquad
 \bm\mu^{-1}=\operatorname{diag}(K,K,C).
 \label{eq:pol:response}
\end{equation}
The physical mode equation is
\begin{equation}
 \big[\bm k\times\bm\mu^{-1}(\bm k\times\cdot)
       +\omega^2\bm\varepsilon\big]\bm E=0,
 \qquad \bm k\cdot\bm\varepsilon\bm E=0.
 \label{eq:pol:eigenproblem}
\end{equation}
Its two independent solutions can be chosen as
\begin{align}
 \bm E_1&\parallel\hat{\bm N},
 &\omega_1^2&=k_r^2+\frac CK k_\perp^2,\\
 \bm E_2&\parallel D k_r\hat{\bm t}-K k_\perp\hat{\bm r},
 &\omega_2^2&=k_r^2+\frac KD k_\perp^2.
 \label{eq:pol:eigenvectors}
\end{align}
\begingroup\color{RevisionOrange}
The Gauss constraint is $\bm k\cdot\bm\varepsilon\bm E=0$. The second electric eigenvector has a longitudinal component at finite field strength and approaches a transverse Maxwell vector at infinity~\cite{ObukhovRubilar2002}.
\par\endgroup

Writing $c_1^2=C/K$ and $c_2^2=K/D$, the mode Hamiltonians are
\begin{equation}
 H_\sigma=\frac12\left[-\frac{\mathcal E^2}{f}
       +fp_r^2+\frac{c_\sigma^2J^2}{r^2}\right]=0.
 \label{eq:pol:H}
\end{equation}
Here $\mathcal E=-p_t$ and $J$ is the magnitude of the angular momentum. Hamilton's equations give
\begin{equation}
 \dot r^2=\mathcal E^2-J^2\frac{fc_\sigma^2}{r^2},\qquad
 |\dot\psi|=\frac{c_\sigma^2J}{r^2},\qquad
 \dot t=\frac{\mathcal E}{f}.
 \label{eq:pol:ray}
\end{equation}
\begingroup\color{RevisionOrange}
Dots denote an affine parameter for the chosen optical metric. Spherical symmetry fixes the ray plane, and reflection of the ray plane combined with reversal of the background field restores the magnetic monopole. The two eigenvectors have different reflection parities under this symmetry, which keeps the sectors separate at leading geometric-optics order. Mode 1 has a tangential screen electric vector and mode 2 a radial one, including across a crossing of local characteristic speeds.
\par\endgroup

The underlying photon field is treated in the test-radiation, leading-eikonal approximation. The finite-frequency coupled gravitational-electromagnetic equations and the mode-stability inequalities elsewhere in the paper are distinct from this transport problem. No conversion amplitude into gravitational radiation is calculated here.

\subsection{Observer geometry, frequency shift, and an explicit source}
\label{sec:pol:source}
Choose an observer direction and orthonormal screen axes
\begin{equation}
 \begin{aligned}
 \bm o&=(\sin i,0,\cos i),\\
 \bm e_X&=(0,1,0),\qquad
 \bm e_Y=(-\cos i,0,\sin i).
 \end{aligned}
 \label{eq:pol:screen}
\end{equation}
For screen coordinates $X=b\cos\vartheta$, $Y=b\sin\vartheta$, let $\bm s=\cos\vartheta\,\bm e_X+\sin\vartheta\,\bm e_Y$. Along a backward spatial ray,
\begin{equation}
 \hat{\bm r}(\psi)=\cos\psi\,\bm o+\sin\psi\,\bm s.
 \label{eq:pol:plane}
\end{equation}
Equatorial crossings are therefore the roots
\begin{equation}
 \cos i\cos\psi+\sin i\sin\vartheta\sin\psi=0,
 \qquad \psi_n=\psi_0+n\pi,
 \label{eq:pol:crossings}
\end{equation}
where $0<\psi_0<\pi$. Each root contributes only when its radius belongs to the emitting surface. We label $n=0$ the direct crossing and $n\geq1$ the higher crossings. This is a geometric crossing count, including nonemitting crossings through the central hole of the source.

The prescribed circular source velocity is
\begin{equation}
 \begin{aligned}
 u_e^\mu&=u^t(1,0,0,\Omega),\qquad \Omega=\sqrt{\frac{f'}{2r}},\\
 u^t&=(f-r^2\Omega^2)^{-1/2}.
 \end{aligned}
 \label{eq:pol:fluid}
\end{equation}
\begingroup\color{RevisionOrange}
The prescribed emitting sheet extends over $6M<r<30M$, where the circular emitter motion is timelike and stable in all three comparison geometries. Circular motion is specified kinematically. The orbiting emitter generally sees both electric and magnetic fields, and the source prescription imposes no ideal-MHD condition.
\par\endgroup

\begingroup\color{RevisionOrange}
The emitter measures $\omega_e=-p_\mu u_e^\mu$, using the wave covector $p_\mu$. With the orientation in Eq.~\eqref{eq:pol:screen}, $b_z=p_\varphi/\mathcal E=-X\sin i$ and
\par\endgroup
\begin{equation}
 g_\sigma=\frac{\omega_o}{\omega_e}
     =\frac{1}{u^t(r_\sigma)[1-\Omega(r_\sigma)b_z]}.
 \label{eq:pol:redshift}
\end{equation}
The algebraic redshift formula is the same for both modes, but their crossing radii usually differ. Positive $\Omega$ makes the negative-$X$ side approach the observer.

To separate propagation from unknown source microphysics, introduce the wave-action occupation $n_\sigma$ on each positive-frequency characteristic sheet. In a lossless geometric-optics region it obeys the collisionless Hamiltonian equation $\{H_\sigma,n_\sigma\}=0$. At a disk crossing we prescribe the jump
\begin{equation}
 \Delta n_\sigma= n_* w_\sigma\,\mathcal J(r)
       \left(\frac{\omega_e}{\omega_*}\right)^{-(3+s)},
 \qquad w_1=w_2=\frac12.
 \label{eq:pol:occupation}
\end{equation}
\begingroup\color{RevisionOrange}
The numerical examples use $s=1$ and incoherent occupations. Equal $w_\sigma$ specifies equal modal occupation injection in these variables.
\par\endgroup

\begingroup\color{RevisionOrange}
The radial profile follows the logarithmic shape of Ref.~\cite{NEDPOLHuang2026}, with a common length scale:
\par\endgroup
\begin{align}
 \mathcal J(r)&=W(r)\exp\left[-2\ln\frac{r}{2M}
                     -\frac12\left(\ln\frac{r}{2M}\right)^2\right],\\
 W(r)&=S\!\left(\frac{r-6M}{0.4M}\right)
       S\!\left(\frac{30M-r}{0.4M}\right),\\
 S(t)&=\begin{cases}
 0,&t\leq0,\\
 6t^5-15t^4+10t^3,&0<t<1,\\
 1,&t\geq1.
 \end{cases}
 \label{eq:pol:emissivity}
\end{align}
The smooth edges avoid a discontinuity-dependent pixel signal. Keeping the same $2M$ scale and radial window in NED, RN, and Schwarzschild comparisons prevents a change of the source prescription from being counted as a propagation effect.

At asymptotic infinity the detector is in the Maxwell regime, and specific intensity is proportional to $\omega_o^3 n_\sigma$. At $\omega_o=\omega_*$, Eq.~\eqref{eq:pol:occupation} therefore gives
\begin{equation}
 \frac{I_\sigma(X,Y)}{I_*}
   =\sum_{n\ \text{emitting}}w_\sigma
       g_{\sigma n}^{3+s}\mathcal J(r_{\sigma n}).
 \label{eq:pol:intensity}
\end{equation}
\begingroup\color{RevisionOrange}
The source prescription uses occupation along each characteristic and converts to specific intensity at the asymptotically Maxwell detector. A microscopic NED emissivity would require charged-particle dynamics, modal excitation, and the anisotropic local phase-space measure. The infinitesimally thin sheet specifies a finite occupation increment at each emitting crossing.
\par\endgroup

\subsection{Stokes geometry and a polarization selection rule}
\label{sec:pol:stokes}
In this section $Q,U,V$ denote Stokes parameters; the charge ratio is written explicitly as $q/M$. At infinity the electric axes of the two intrinsic modes are
\begin{equation}
 \bm e_1=(-\sin\vartheta,\cos\vartheta),\qquad
 \bm e_2=(\cos\vartheta,\sin\vartheta).
 \label{eq:pol:axes}
\end{equation}
\begingroup\color{RevisionOrange}
Adding the intensities of the incoherent modes yields
\par\endgroup
\begin{equation}
 \boxed{I=I_1+I_2,\qquad
 Q+iU=(I_2-I_1)e^{2i\vartheta},\qquad V=0.}
 \label{eq:pol:Stokes}
\end{equation}
The sign of an individual electric vector is irrelevant. In particular,
\begin{equation}
 P=|I_2-I_1|\leq I,\qquad
 \chi=\tfrac12\operatorname{arctan2}(U,Q)\quad(\bmod\ \pi).
 \label{eq:pol:Pchi}
\end{equation}
\begingroup\color{RevisionOrange}
For $P>0$, $\operatorname{atan2}(U,Q)$ gives the polar angle of $(Q,U)$ measured from the positive $Q$ axis, with both components determining the quadrant. The electric-vector position angle (EVPA) $\chi$ is half this angle, modulo $\pi$.
\par\endgroup

In a screen basis rotated through $\vartheta$,
\begin{equation}
 Q_R=I_2-I_1,\qquad
 U_R=\operatorname{Im}\big[(Q+iU)e^{-2i\vartheta}\big]=0.
 \label{eq:pol:selection}
\end{equation}
\begingroup\color{RevisionOrange}
The raw image has radial EVPA for $I_2>I_1$ and tangential EVPA for $I_1>I_2$. A transition between them passes through zero linear polarization. This rule holds for any image order or radial profile with diagonal occupation. A coherent source could produce $U_R$ or $V$ through off-diagonal modal covariance.
\par\endgroup

We quantify cancellation and spatial organization in a circular aperture $\mathcal A$ by
\begin{align}
 m_{\rm net}&=\frac{|\int_{\mathcal A}(Q+iU)\,\dd^2X|}{\Phi_I},\qquad
 m_{\rm res}=\frac{\int_{\mathcal A}P\,\dd^2X}{\Phi_I},\\
 \beta_2&=\frac{\int_{\mathcal A}(Q+iU)e^{-2i\vartheta}\,\dd^2X}{\Phi_I},
 \qquad \Phi_I=\int_{\mathcal A}I\,\dd^2X.
 \label{eq:pol:observables}
\end{align}
The first and third quantities are the image-domain measures used in Ref.~\cite{NEDPOLHuang2026}. The second distinguishes a locally polarized image from the portion surviving global cancellation. Equation~\eqref{eq:pol:Stokes} implies the exact raw-image identity
\begin{equation}
 \boxed{\beta_2=\frac{\Phi_2-\Phi_1}{\Phi_2+\Phi_1}\in\mathbb R,}
 \qquad \Phi_\sigma=\int_{\mathcal A}I_\sigma\,\dd^2X.
 \label{eq:pol:betaidentity}
\end{equation}
\begingroup\color{RevisionOrange}
Thus $\arg\beta_2$ takes the values $0$ or $\pi$ when $\beta_2\ne0$. A face-on axisymmetric source has $m_{\rm net}=0$ and can have $m_{\rm res}>0$.
\par\endgroup

\begingroup\color{RevisionOrange}
We convolve $I,Q,U$ separately before computing $P$ and $\chi$~\cite{NEDPOLDexter2016,NEDPOLMoscibrodzka2018}. A circular Gaussian mixes adjacent screen axes, so the blurred local EVPA can depart from Eq.~\eqref{eq:pol:selection}. A real circular kernel acts within each angular Fourier sector and preserves the reality of the integrated $m=2$ coefficient in a circular aperture.
\par\endgroup

\subsection{A source-independent backlighting limit}
\label{sec:pol:backlighting}
A useful limiting experiment places an isotropic, unpolarized background at infinity and removes the disk. With the same asymptotic frequency and with incoherent half-intensities in the two channels,
\begin{equation}
 I_\sigma(b)=\frac{I_\infty}{2}\Theta(b-b_{c,\sigma}).
 \label{eq:pol:backlight}
\end{equation}

Both modes are absent below the smaller capture radius. In the annulus between the two radii only one mode reaches the distant source, giving unit local linear polarization. The EVPA is radial for $b_{c,1}>b_{c,2}$ and tangential for $b_{c,2}>b_{c,1}$. The uniform background is unpolarized above both radii.

\begin{figure*}[tbp]
 \centering
 \includegraphics[width=.485\textwidth]{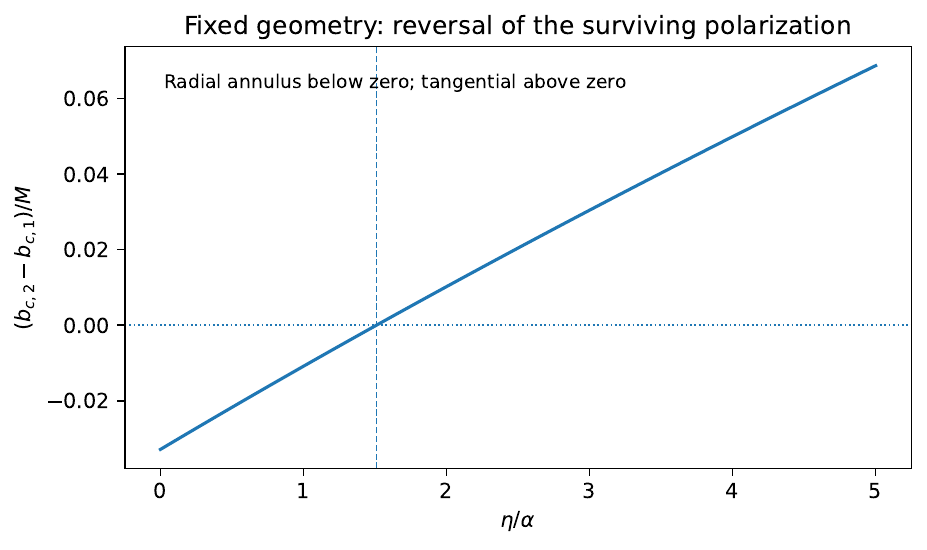}\hfill
 \includegraphics[width=.485\textwidth]{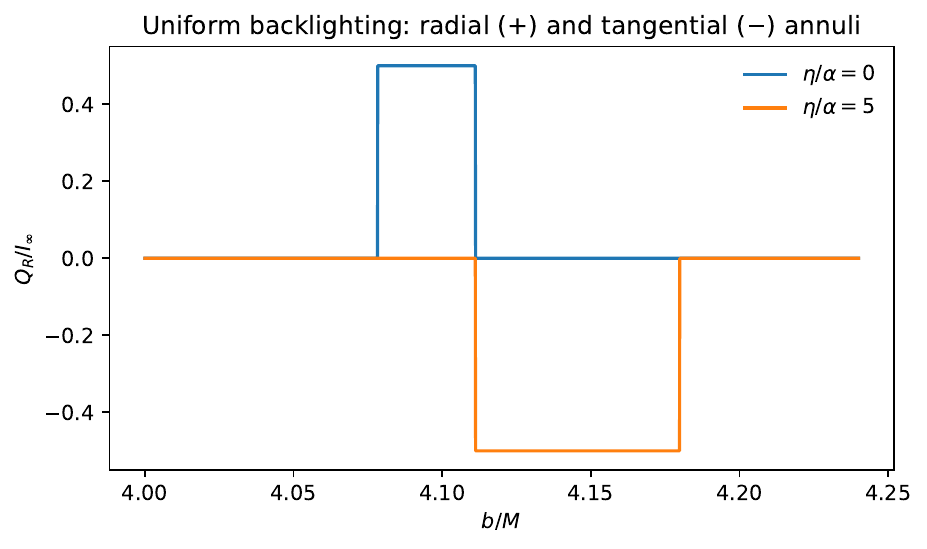}
 \caption{Intrinsic NED polarization at fixed geometry. Left: signed difference of capture impact parameters as the second-invariant coupling changes. The vertical marker is $e_{\rm cap}$; no background parameter changes. Right: the radial-basis Stokes parameter for uniform asymptotic backlighting, normalized by the unobscured intensity. Positive and negative plateaus are respectively radial and tangential. Their local polarization fraction is unity because only one mode survives. The discontinuities are ideal geometric-optics capture edges, before instrumental averaging.}
 \label{fig:pol:backlight}
\end{figure*}

Figure~\ref{fig:pol:backlight} shows how the sign change in $b_{c,2}-b_{c,1}$ switches the surviving annulus polarization from radial to tangential.

Distinct NED capture boundaries and their ray-traced images have already been investigated~\cite{dePaula2026}. Here the additional result is their Stokes interpretation and its coupling dependence within an exactly isometric family. For $e=\eta/\alpha$ and $\delta=1$, $b_{c,1}$ is fixed whereas $b_{c,2}$ grows monotonically. Equality occurs at
\begin{equation}
 e=e_{\rm cap}=\PolEqualCapture,
 \label{eq:pol:ecap}
\end{equation}
\begingroup\color{RevisionOrange}
for the fiducial background. Table~\ref{tab:pol:capture} gives the two impact parameters. The annulus shrinks to zero at $e_{\rm cap}$, while the two winding patterns still differ by Eq.~\eqref{eq:polarized-strong-deflection}.
\par\endgroup

\begin{table}[tbp]
\caption{Intrinsic optical capture at fixed $M,q,\alpha,\gamma$ with $\delta=1$. All radii are in units of $M$. The first mode has $r_{c,1}/M=2.108806$ and $b_{c,1}/M=4.111136$ in every row.}
\label{tab:pol:capture}
\begin{ruledtabular}\begin{tabular}{rrrr}
$e$&$r_{c,2}/M$&$b_{c,2}/M$&$(b_{c,2}-b_{c,1})/M$\\\hline
0.000000&2.077565&4.078237&-0.032899\\
1.500000&2.108373&4.110908&-0.000228\\
1.510843&2.108587&4.111136&0.000000\\
5.000000&2.171803&4.179841&0.068704\\
\end{tabular}\end{ruledtabular}\end{table}

\subsection{Thin-surface NED images and higher crossings}
\label{sec:pol:NEDimages}

\begin{figure*}[tbp]
 \centering
 \includegraphics[width=.485\textwidth]{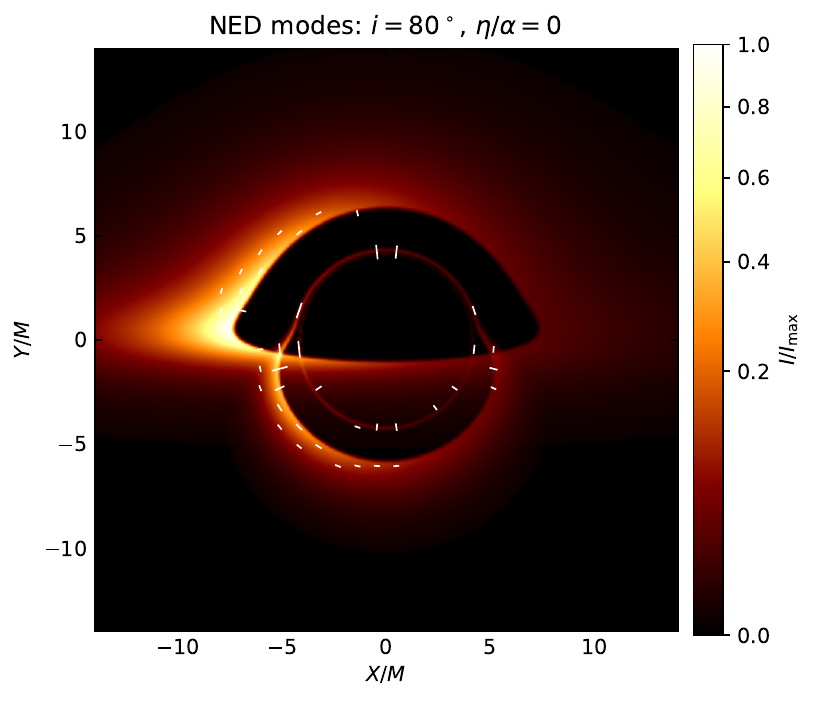}\hfill
 \includegraphics[width=.485\textwidth]{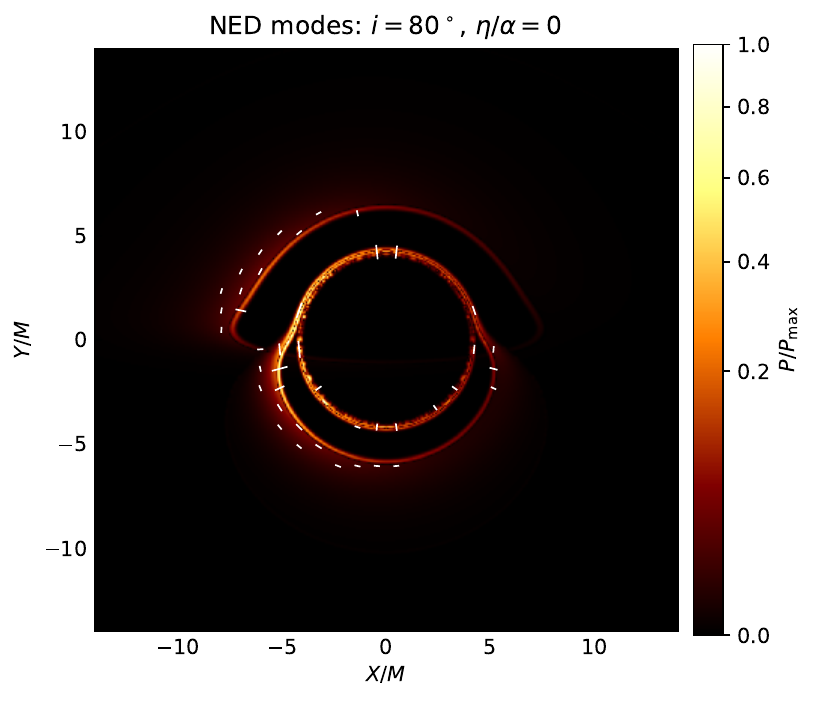}\\
 \includegraphics[width=.485\textwidth]{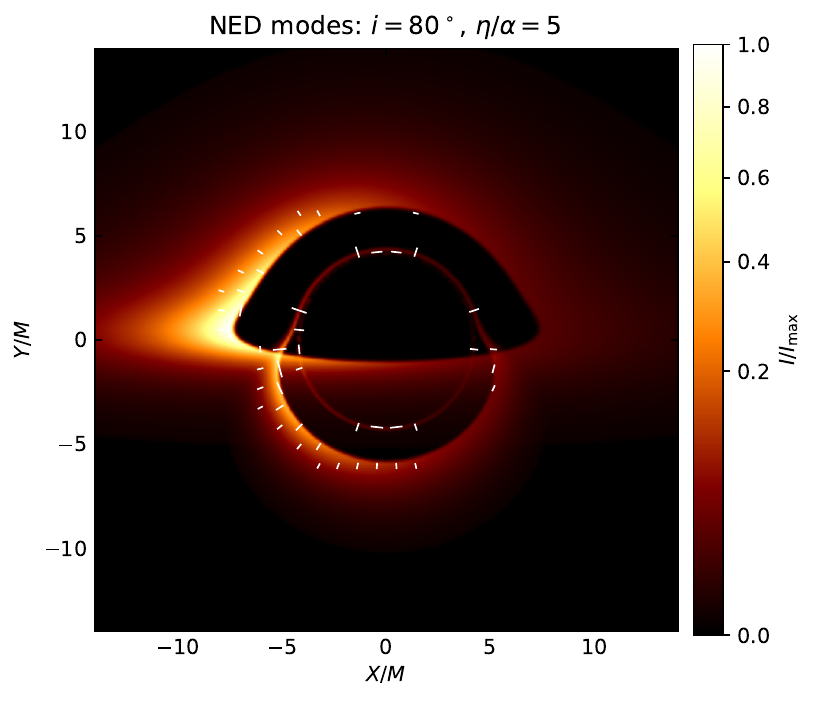}\hfill
 \includegraphics[width=.485\textwidth]{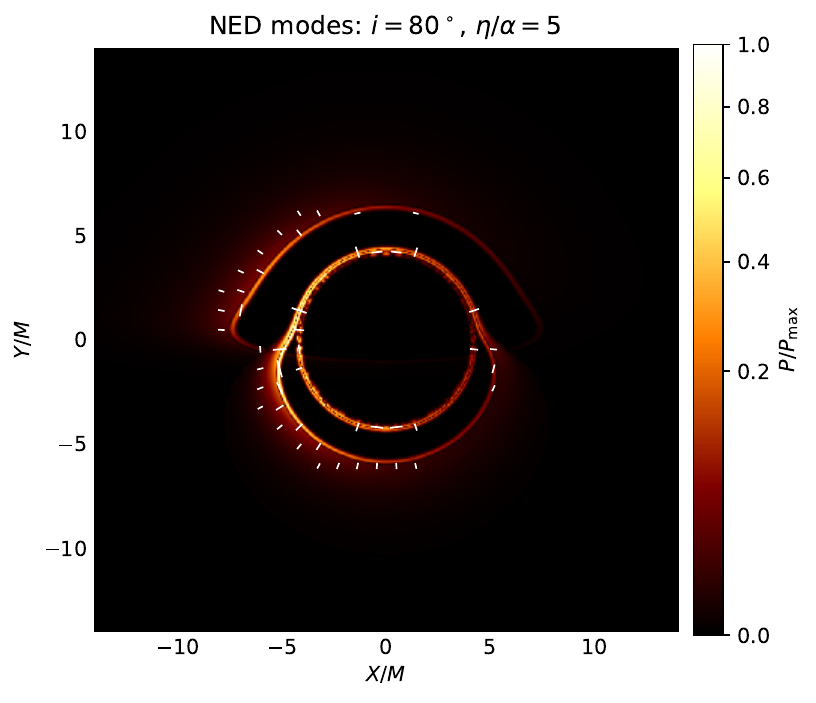}
 \caption{\rev{Intrinsic NED images of the equal-occupation surface at $i=80^\circ$. Left: total intensity. Right: linearly polarized intensity. Top and bottom rows: $e=0$ and $e=5$ on the same metric. Each ray contributes through its first four geometric crossings. The circular Gaussian has FWHM $0.12M$. Each panel has its own peak normalization and a square-root display scale. White ticks indicate EVPA, with lengths proportional to the square root of polarized intensity. Table~\ref{tab:pol:images} gives the unblurred aperture statistics.}}
 \label{fig:pol:80}
\end{figure*}

The numerical background is the regular example with $\gamma=1/2$, $q/M=0.979686796972128$, and $\alpha/M^2=0.106642913351279$. We hold the metric and source fixed and set $e=0$ or $5$ at $\delta=1$. At $i=80^\circ$, source rotation and lensing produce the crescent in Fig.~\ref{fig:pol:80}. The modes sample different emitting radii and crossing counts. Polarization is strongest around narrow lensed features, where the transfer maps differ most, and weaker across most of the direct image.

\begin{figure*}[tbp]
 \centering
 \includegraphics[width=.485\textwidth]{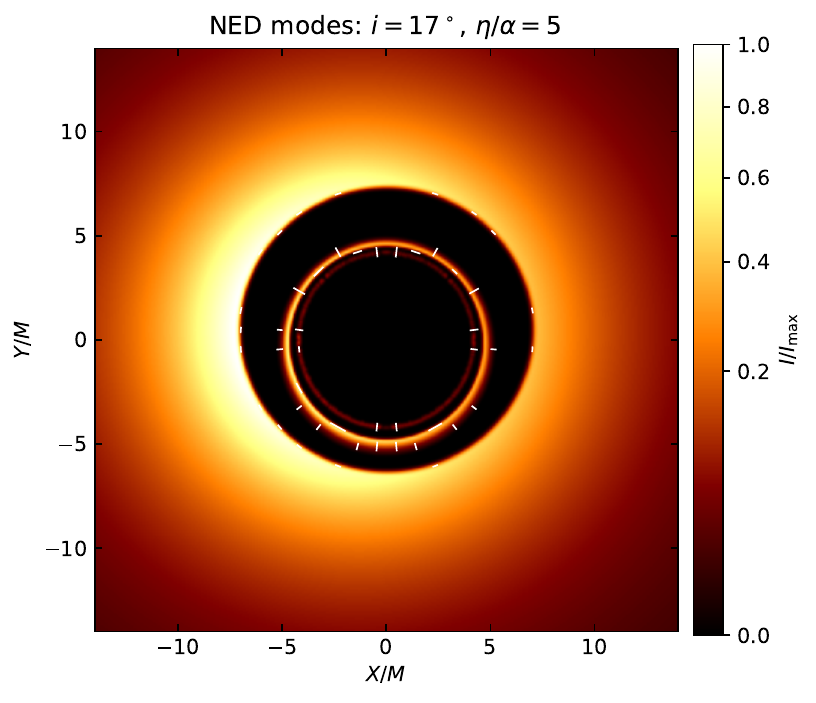}\hfill
 \includegraphics[width=.485\textwidth]{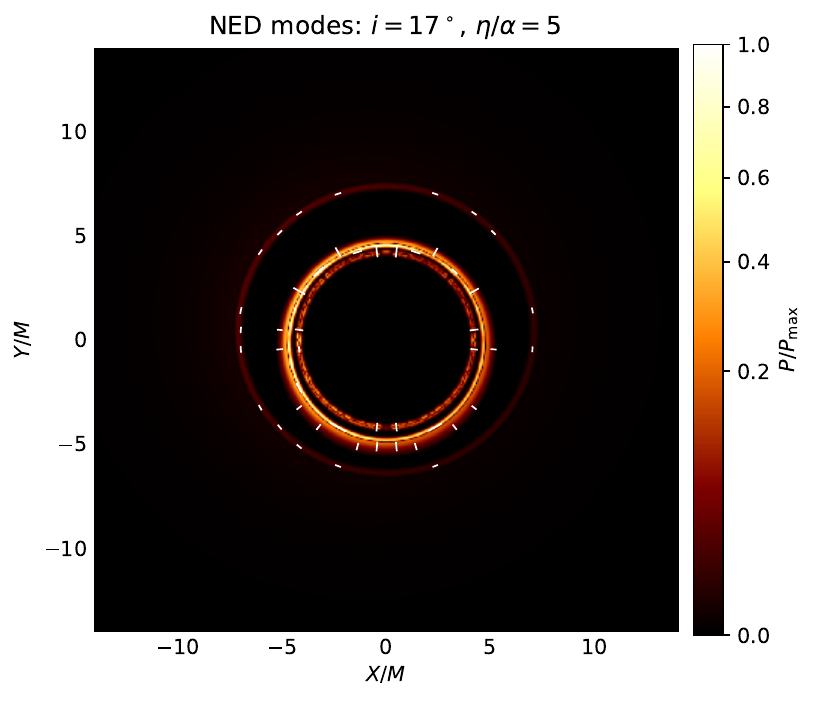}
 \caption{Same intrinsic modal source at $i=17^\circ$ and $\eta/\alpha=5$. The total-intensity and polarized-intensity normalizations are independent. The nearly circular projected source produces much greater global cancellation than a local polarization map alone suggests. Display averaging and tick conventions are those of Fig.~\ref{fig:pol:80}.}
 \label{fig:pol:17}
\end{figure*}

At $i=17^\circ$, the near-axisymmetric images in Fig.~\ref{fig:pol:17} exhibit strong azimuthal cancellation even though narrow features remain polarized.

\begingroup\color{RevisionOrange}
Varying $e$ changes the relative intensities of the two modes, whose polarization axes are fixed by Eq.~\eqref{eq:pol:axes}.
\par\endgroup

\begin{table*}[tbp]
\caption{\rev{Image-domain quantities for a circular aperture $b<14M$. Intrinsic NED rows use the equal-occupation sheet. Maxwell rows use a power-law synchrotron source with the indicated field orientation and an independent luminosity normalization. Fractions are percentages. The resolved fraction uses the unblurred polar images. The signed NED entries use refined four-crossing Gauss quadrature. All rows include the first four geometric crossings.}}
\label{tab:pol:images}
\begin{ruledtabular}\begin{tabular}{lrrrrrr}
Radiation / geometry&$i$&$e$&$100m_{\rm net}$&$100m_{\rm res}$&$\operatorname{Re}\beta_2$&$\operatorname{Im}\beta_2$\\\hline
NED modes&80&0&\rev{$0.0014$}&$0.653$&\rev{$0.00019$}&$0$\\
NED modes&80&5&\rev{$0.0037$}&$1.1$&\rev{$-0.00040$}&$0$\\
NED modes&17&5&\rev{$0.00011$}&$0.602$&\rev{$-0.00029$}&$0$\\
Maxwell / NED, $b_1$&80&--&$52.27$&$74.78$&$-0.64054$&$-0.20773$\\
Maxwell / NED, $b_2$&80&--&$35.71$&$74.97$&$-0.30953$&$-0.41609$\\
Maxwell / NED, vertical&80&--&$71.81$&$74.95$&$0.43536$&$0.031266$\\
Maxwell / RN, $b_1$&80&--&$52.27$&$74.78$&$-0.64054$&$-0.20772$\\
Maxwell / Schwarzschild, $b_1$&80&--&$52.52$&$74.8$&$-0.64393$&$-0.20654$\\
\end{tabular}\end{ruledtabular}\end{table*}

\begin{figure*}[tbp]
 \centering
 \includegraphics[width=.485\textwidth]{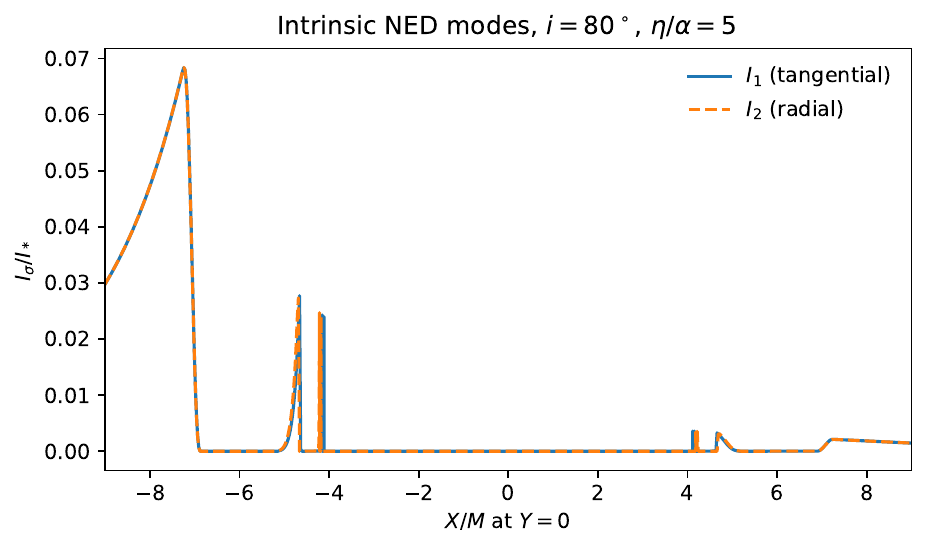}\hfill
 \includegraphics[width=.485\textwidth]{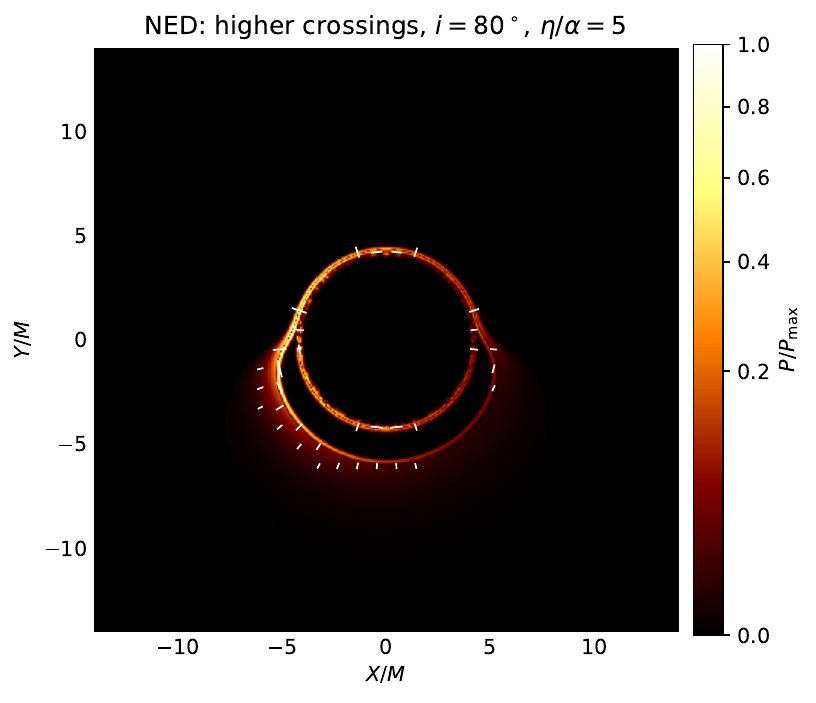}
 \caption{Mode and crossing decomposition at $i=80^\circ$, $\eta/\alpha=5$. Left: unblurred horizontal intensity cuts of the two intrinsic modes, with their common source normalization retained. Right: polarized intensity formed after adding the Stokes parameters of geometric crossings $n=1,2,3$ only. The lensed contribution is spatially concentrated and can affect polarization more strongly than its share of the total flux suggests. The right panel has its own peak normalization and the same display averaging as Fig.~\ref{fig:pol:80}.}
 \label{fig:pol:orders}
\end{figure*}

\begingroup\color{RevisionOrange}
The per-mode horizontal cut and higher-crossing image are shown in Fig.~\ref{fig:pol:orders}. The transparent sheet contributes at each emitting crossing. The polarized intensity is $|\sum_n(Q_n+iU_n)|$, so oppositely signed contributions can cancel in the summed images.
\par\endgroup

\subsection{Maxwell comparison with comoving magnetic-field prescriptions}
\label{sec:pol:Maxwell}
\begingroup\color{RevisionOrange}
For the source-field orientation experiment of Huang et al.~\cite{NEDPOLHuang2026}, we use an independent weak Maxwell field on the same $f(r)$. Its rays follow the metric null cone. The emitter-frame electric direction is
\par\endgroup
\begin{equation}
 \hat{\bm e}'=\frac{\hat{\bm k}'\times\hat{\bm B}'}
                       {|\hat{\bm k}'\times\hat{\bm B}'|}.
 \label{eq:pol:Maxwellemit}
\end{equation}
Primes refer to the comoving orthonormal frame. The source velocity relative to the static tetrad has magnitude $v=r\Omega/\sqrt f$. If $n^{\hat a}=k^{\hat a}/k^{\hat0}$ is the static-frame photon direction, the azimuthal boost gives
\begin{equation}
 \begin{aligned}
 n'_{r,\theta}&=\frac{n_{r,\theta}}{\Gamma_v(1-vn_\varphi)},\\
 n'_\varphi&=\frac{n_\varphi-v}{1-vn_\varphi},
 \qquad \Gamma_v=(1-v^2)^{-1/2}.
 \end{aligned}
 \label{eq:pol:boost}
\end{equation}
After constructing $(0,\hat{\bm e}')$, we boost this polarization four-vector back to the static frame. Its transverse, zero-temporal-component representative is $\bm e=\bm f-f^{\hat0}\bm n$; the null-gauge subtraction leaves the physical polarization unchanged. This step is required before comparing directions from different moving emitters.

There is a simple exact transport method for any static spherical lapse. In the photon plane let $\bm n=n_r\hat{\bm r}+n_t\hat{\bm t}$ and $\bm T=\hat{\bm N}\times\bm n=n_r\hat{\bm t}-n_t\hat{\bm r}$. The normal basis vector is parallel transported. The in-plane transverse vector is parallel transported modulo a multiple of the null tangent: orthogonality, normalization, and reflection symmetry exclude any normal component of its derivative. Consequently the two screen coefficients
\begin{equation}
 A_M=\bm e\cdot\bm T,\qquad B_M=\bm e\cdot\hat{\bm N}
 \label{eq:pol:AB}
\end{equation}
are conserved along the ray. At the observer,
\begin{equation}
 \begin{aligned}
 e_X&=A_M\cos\vartheta-B_M\sin\vartheta,\\
 e_Y&=A_M\sin\vartheta+B_M\cos\vartheta.
 \end{aligned}
 \label{eq:pol:Maxwellscreen}
\end{equation}
We have checked this spherical reduction against numerical parallel transport of the full four-vector with the spacetime connection. No Kerr-specific Walker-Penrose expression is substituted into the NED spacetime.

For a power-law electron index $p=3$, the illustrative optically thin Maxwell emissivity has spectral index $s=(p-1)/2=1$, pitch factor $\sin^2\zeta=1-(\hat{\bm k}'\cdot\hat{\bm B}')^2$, and intrinsic linear fraction $\Pi_0=(p+1)/(p+7/3)=3/4$~\cite{NEDPOLNarayan2021,NEDPOLDexter2016}. A crossing then contributes
\begin{equation}
 \begin{aligned}
 W_M&=g^4\mathcal J(r)\sin^2\zeta,\\
 (I,Q,U)_n/I_*&=W_M\big(1,\Pi_0(e_X^2-e_Y^2),2\Pi_0e_Xe_Y\big).
 \end{aligned}
 \label{eq:pol:MaxwellStokes}
\end{equation}
\begingroup\color{RevisionOrange}
The same emission window is used in both calculations. The normalized angle in Eq.~\eqref{eq:pol:MaxwellStokes} sets the polarization direction, and the independent source amplitudes set the absolute intensities.
\par\endgroup

\begin{figure*}[tbp]
 \centering
 \includegraphics[width=.325\textwidth]{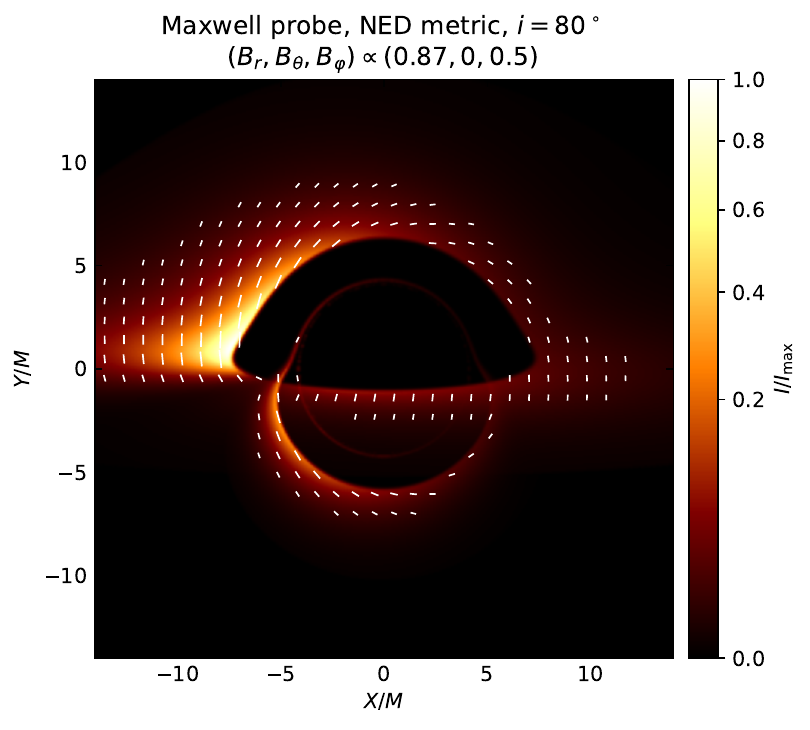}\hfill
 \includegraphics[width=.325\textwidth]{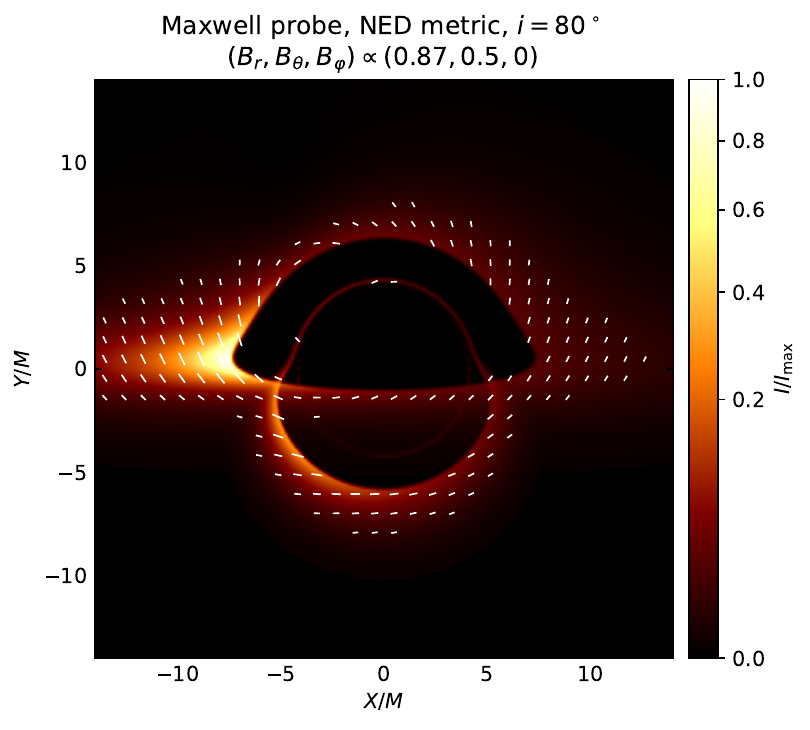}\hfill
 \includegraphics[width=.325\textwidth]{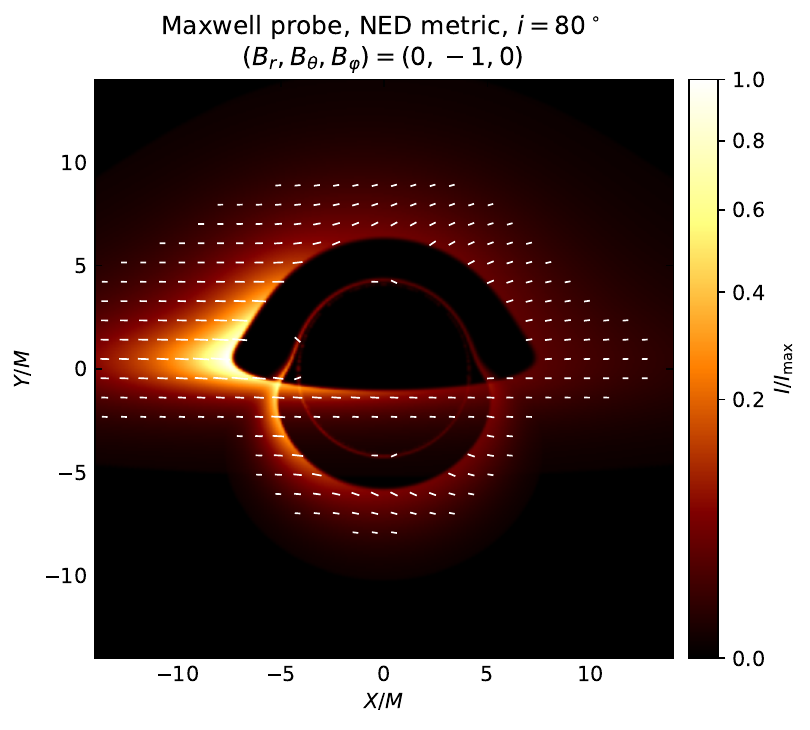}
 \caption{\rev{Maxwell-probe images on the fiducial magnetic metric at $i=80^\circ$ for the three comoving field orientations. The source uses Eq.~\eqref{eq:pol:MaxwellStokes} with $\Pi_0=3/4$. Display conventions follow Fig.~\ref{fig:pol:80}.}}
 \label{fig:pol:Maxwell}
\end{figure*}

\begingroup\color{RevisionOrange}
We label the comoving orientations $(0.87,0,0.5)$ and $(0.87,0.5,0)$ by $b_1$ and $b_2$, following Ref.~\cite{NEDPOLHuang2026}. We also prescribe a vertical direction $(0,-1,0)$ on the equatorial plane. Figure~\ref{fig:pol:Maxwell} shows curved EVPAs generated by the combination of source geometry, aberration, and spherical light bending.
\par\endgroup

\begingroup\color{RevisionOrange}
The same-mass Schwarzschild and mass- and charge-matched RN controls use the same Maxwell source. Table~\ref{tab:pol:images} shows the size of the metric-only change. Varying $\eta$ at fixed geometry leaves these Maxwell images invariant and changes the intrinsic mode-2 image.
\par\endgroup

\subsection{Resolution, verification, and physical interpretation}
\label{sec:pol:verification}
\begin{figure}[tbp]
 \centering
 \includegraphics[width=\linewidth]{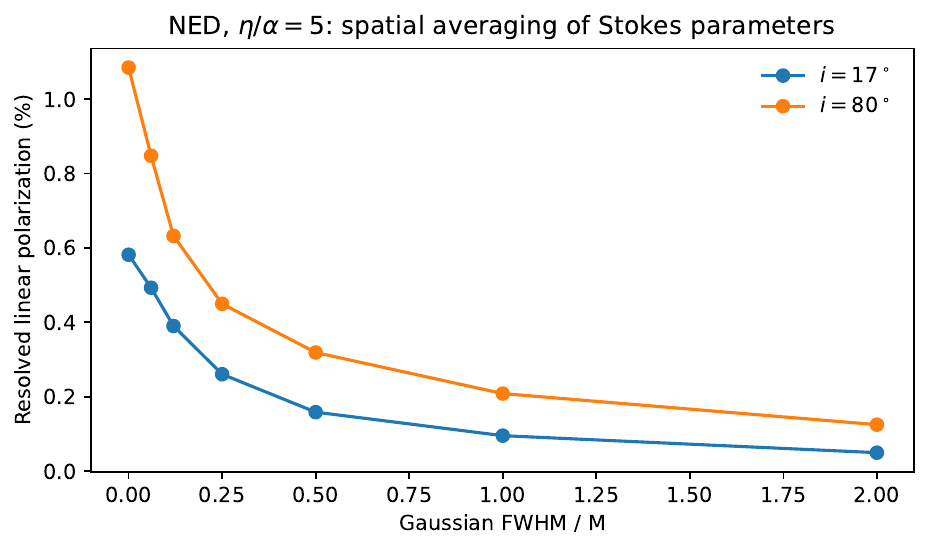}
 \caption{\rev{Resolved linear fraction $m_{\rm res}$ after separately convolving $I$, $Q$, and $U$ with a circular Gaussian. Both inclinations use the same modal source with $e=5$ and aperture $b<14M$.}}
 \label{fig:pol:resolution}
\end{figure}

\begingroup\color{RevisionOrange}
Figure~\ref{fig:pol:resolution} shows how circular Gaussian averaging reduces narrow polarization features while preserving the broad intensity crescent. The widths are screen-plane lengths in units of $M$.
\par\endgroup

For numerical tracing, set $u=1/r$ and $a_\sigma(u)=c_\sigma^2(1/u)$. The angular first integral and a form regular at radial turning points are
\begin{align}
 \left(\frac{\dd u}{\dd\psi}\right)^2
 &=\frac{b^{-2}-fa_\sigma u^2}{a_\sigma^2},\label{eq:pol:uFirst}\\
 \frac{\dd^2u}{\dd\psi^2}
 &=-\frac{a_{\sigma,u}}{b^2a_\sigma^3}
 -\frac12\left[\frac{f_u u^2+2fu}{a_\sigma}
       -\frac{fu^2a_{\sigma,u}}{a_\sigma^2}\right].
 \label{eq:pol:uSecond}
\end{align}
The asymptotic initial conditions are $u(0)=0$ and $u_{,\psi}(0)=1/b$. These equations avoid sign-switching a square root at closest approach. Rays terminate at the outer horizon or their return to infinity. The disk-crossing angles are known from Eq.~\eqref{eq:pol:crossings}, so there is no finite-radius camera approximation. The production integration uses fourth-order Runge-Kutta steps with cubic Hermite output at crossings, and a smaller step for very small impact parameters. An independent adaptive integration evolves the radial Hamiltonian velocity rather than $u_{,\psi}$.

The exterior mass function is evaluated with the convergent series
\begin{equation}
 f=1-\frac{2M}{r}+\frac{q^2}{r^2}
       \sum_{j=0}^{\infty}\frac{(-1)^j L_j(-\gamma)}{4j+1}
                      \left(\frac{r_0}{r}\right)^{4j},
 \label{eq:pol:Laguerre}
\end{equation}
\begingroup\color{RevisionOrange}
where $L_j$ is a Laguerre polynomial. This generating series converges for $x<1$, which holds throughout the fiducial exterior. We use eighteen terms and compare against the exact radial integral.
\par\endgroup

\begingroup\color{RevisionOrange}
Eleven exact symbolic checks cover the Fresnel factorization, the electric eigenvectors and Gauss constraint, the ray equations, the Stokes identities, spherical Maxwell transport, and the metric series. The exterior series and direct mass integral agree to about $2.3\times10^{-16}$ in $f$ at the tested radii. Across 42 ray comparisons the largest emitter-region discrepancy is $2.8\times10^{-13}/M$ in inverse radius. Full four-vector Maxwell transport agrees with the spherical prescription to $1.9\times10^{-12}$. The equal-cone, equal-occupation RN control gives zero $Q,U$, and the face-on check gives $m_{\rm net}<3\times10^{-19}$.
\par\endgroup

\begingroup\color{RevisionOrange}
The displayed images use 720 azimuthal samples, a refined impact grid, the first four geometric crossings, and 960 pixels per screen axis. The signed NED entries in Table~\ref{tab:pol:images} use four crossings and composite Gauss--Legendre integration in $b$ away from each capture edge and in $\ln|b-b_{c,\sigma}|$ near it. We integrated each mode separately and checked common-node quadrature, radial and angular refinement, and a seven-crossing cutoff. The refined integrations give $100m_{\rm net}\simeq1.1\times10^{-4}$ at $17^\circ$, where azimuthal cancellation is strongest. The zero-beam endpoint in Fig.~\ref{fig:pol:resolution} retains finite pixel sampling.
\par\endgroup

\begingroup\color{RevisionOrange}
The spherical selection rule fixes the two local EVPA directions. The source and crossing maps determine the sign and magnitude of the Stokes difference, and the beam width controls how much of it survives averaging.
\par\endgroup

\section{Thermodynamics and the regularity constraint}\label{sec:thermo}
\subsection{Horizon mass and the first law}
For a horizon at $r_h$, the full solution family gives
\begin{align}
 M(r_h,q,\alpha,\gamma,\Lambda)
 =\frac{r_h}{2}-\frac{\Lambda r_h^3}{6}
 -\int_{r_h}^{\infty}s^2\ell\!\left(\frac{q^2}{2s^4}\right)\dd s.
 \label{eq:horizonmass}
\end{align}
At a nonextremal outer horizon,
\begin{align}
 T_H&=\frac{f'(r_+)}{4\pi}
 =\frac{1-\Lambda r_+^2-2m'(r_+)}{4\pi r_+},\label{eq:T}\\
 S&=\pi r_+^2.\label{eq:S}
\end{align}
Explicitly,
\begin{equation}\label{eq:Texplicit}
 T_H=\frac{1}{4\pi r_+}\left[
 1-\Lambda r_+^2-
 \frac{q^2r_+^2}{r_+^4+r_0^4}\ee^{-\gamma r_0^4/(r_+^4+r_0^4)}
 \right].
\end{equation}
The entropy is the Einstein area entropy: the matter action contains no explicit curvature coupling. The horizon first-law interpretation is consistent with the covariant black-hole-mechanics framework for NED and Noether-charge entropy \cite{Rasheed1997,IyerWald1994}.

For $\Lambda=0$, differentiating Eq.~\eqref{eq:horizonmass} at fixed independent variables gives
\begin{equation}\label{eq:firstlaw}
 \dd M=T_H\dd S+\Phi_m\dd q
 +\mathcal A_\alpha\dd\alpha+\mathcal A_\gamma\dd\gamma,
\end{equation}
where
\begin{align}
 \Phi_m&=-q\int_{r_+}^{\infty}\frac{\ell_{\cF}}{s^2}\dd s,\label{eq:Phi}\\
 \mathcal A_\alpha&=-\int_{r_+}^{\infty}s^2\ell_\alpha\dd s,\qquad
 \mathcal A_\gamma=-\int_{r_+}^{\infty}s^2\ell_\gamma\dd s.\label{eq:conjugates}
\end{align}
\begingroup\color{RevisionOrange}
The material derivatives in these integrals are at fixed $\cF$. The magnetic potential is positive for $q>0$ and follows from the variation of the horizon mass with monopole charge. As $\alpha\to0$ at fixed $r_+,q,\gamma$, $\Phi_m\to q/r_+$ and $2\alpha\mathcal A_\alpha\to0$. The weak-field falloff guarantees convergence.
\par\endgroup

The useful identities
\begin{equation}\label{eq:couplingidentities}
 \alpha\ell_\alpha=\cF\ell_{\cF}-\ell,\qquad
 \ell_\gamma=-z\ell
\end{equation}
follow directly from Eq.~\eqref{eq:L}. Under length scaling, $[M]=[q]=L$, $[S]=[\alpha]=L^2$, whereas $\gamma$ is dimensionless. Euler's identity yields
\begin{equation}\label{eq:Smarr}
 \boxed{M=2T_HS+q\Phi_m+2\alpha\mathcal A_\alpha.}
\end{equation}
\begingroup\color{RevisionOrange}
The term $\mathcal A_\gamma\dd\gamma$ enters the first law, and $\gamma$ has zero scaling weight in the Smarr relation. Both second-invariant conjugates vanish on the magnetic solution. With $P=-\Lambda/(8\pi)$, the algebraic relations acquire $V\dd P$ and $-2PV$ respectively, where $V=4\pi r_+^3/3$.
\par\endgroup

\subsection{\rev{Thermodynamic variations on the mass-tuned branch}}
\begingroup\color{RevisionOrange}
At fixed $q,\alpha,\gamma$ the regularity condition selects one mass. A fixed-charge curve with varying horizon size therefore lies in the full family and passes through the mass-tuned solution at a single point on the outer-horizon branch.
\par\endgroup

For the full family at fixed charge and couplings,
\begin{equation}\label{eq:Cq}
 C_q=2\pi r_+^2
 \frac{1-\Lambda r_+^2-2m'(r_+)}
 {-1-\Lambda r_+^2+2m'(r_+)-2r_+m''(r_+)}.
\end{equation}

The expression follows from $C_q=T_H(\partial S/\partial T_H)_q$ in the full family. Along the regular family with fixed $\alpha,\gamma$ and $q>0$,

\begin{equation}\label{eq:regularvariation}
 \dd M=\frac{3M}{2q}\dd q,
\end{equation}

since $M\propto q^{3/2}$. Restricting the first law to this curve preserves the area entropy.

\begin{figure}[tbp]
 \includegraphics[width=\linewidth]{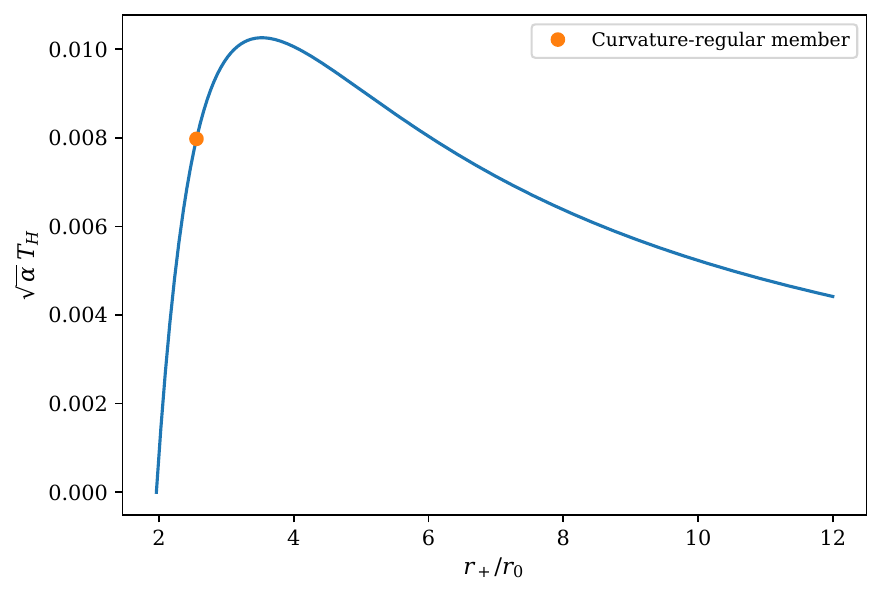}
 \caption{\rev{Hawking temperature along the large-radius outer-horizon branch at fixed $\alpha=1$, $q=3$, and $\gamma=1/2$. The marked point is the unique mass-tuned solution on the plotted curve.}}
 \label{fig:temperature}
\end{figure}

The marked point in Fig.~\ref{fig:temperature} locates the mass-tuned solution on the fixed-charge temperature curve of the full family.

\begingroup\color{RevisionOrange}
For Eq.~\eqref{eq:example}, $T_H=0.0079759865$. The conjugates in the same units are $\Phi_m=0.7944127151$, $\mathcal A_\alpha=-0.0081708182$, and $\mathcal A_\gamma=-0.0054703348$. The heat capacity is a local response along the full-family curve. A canonical phase analysis would require specifying the thermal boundary conditions.
\par\endgroup

\section{Gravitational-wave radiation from neutral bound orbits}
\label{sec:gw}

\begingroup\color{RevisionOrange}
A neutral compact body with $\mu\ll M$ follows a timelike geodesic at leading order in $\epsilon=\mu/M$. We set $\Lambda=0$ and neglect the body's spin, charge, finite size, and self-force. From these trajectories we compute leading-quadrupole waveforms using the numerical kludge of Ref.~\cite{NEDGWBabak2007}. This approach uses flat-space emission and omits the coupled propagation and dissipation governed by the Einstein--NED perturbation equations~\cite{Nomura2020}. We denote the orbital precession index by $\nu_{\rm orb}$.
\par\endgroup

\subsection{Background normalization and comparison families}
\label{sec:gw:background}
The lapse and mass equation required below are
\begin{align}
 f(r)&=1-\frac{2m(r)}r,\label{eq:gw:f}\\
 m(r)&=M-\frac{q^2}{2}\int_r^\infty
 \frac{s^2\exp[-\gamma r_0^4/(s^4+r_0^4)]}{s^4+r_0^4}\,\mathrm ds,
\label{eq:gw:m}\\
 m'(r)&=\frac{q^2r^2}{2(r^4+r_0^4)}
 \exp\!\left[-\frac{\gamma r_0^4}{r^4+r_0^4}\right].\label{eq:gw:mp}
\end{align}
Here $r_0^4=\alpha q^2/2$. The mass tuning is
$M=q^2I_\gamma(\infty)/(2r_0)$, where
\begin{equation}
 I_\gamma(\infty)=\frac{\pi}{2\sqrt2}
 {}_1F_1\!\left(\frac14;1;-\gamma\right).
 \label{eq:gw:Iinf}
\end{equation}
For numerical comparisons define $Q=|q|/M$, $\bar\alpha=\alpha/M^2$, and
$\rho_0=r_0/M$. On the regular family these obey
\begin{equation}
 \rho_0=\frac{Q^2I_\gamma(\infty)}2,
 \qquad \bar\alpha=\frac{Q^6 I_\gamma(\infty)^4}{8}.
 \label{eq:gw:tuning}
\end{equation}
\begingroup\color{RevisionOrange}
The mass constraint fixes the relation among $M$, $q$, $\alpha$ and $\gamma$. With $\lambda_c(\gamma)$ the extremal threshold, the mass-tuned black-hole condition is
\par\endgroup
\begin{equation}
 Q\leq Q_{\max}(\gamma)
 =\frac{2}{I_\gamma(\infty)\sqrt{\lambda_c(\gamma)}}.
 \label{eq:gw:Qmax}
\end{equation}
We use strictly nonextremal examples.

The fiducial geometry is the example already used in the optical analysis,
$\alpha=1$, $q=3$, $\gamma=1/2$, with
$M=3.062203154387667$ in those units. In ADM-mass units it has
\begin{equation}
 \begin{aligned}
 Q&=0.979686796972128,\\
 \bar\alpha&=0.106642913351279,\\
 \rho_0&=0.475629878780271.
 \end{aligned}\label{eq:gw:fiducial}
\end{equation}
\begingroup\color{RevisionOrange}
Its horizons are $r_-/M=0.691230630264446$ and $r_+/M=1.216387789844916$, with $r_\chi<r_+$. The example uses a large magnetic charge to compare the theoretical predictions.
\par\endgroup

\begingroup\color{RevisionOrange}
The same-mass Schwarzschild control measures the total departure from an uncharged geometry. Reissner--Nordstr\"om (RN) at the same $M,q$, with $f_{\rm RN}=1-2M/r+q^2/r^2$, isolates the nonlinear correction. Regular NED charge scans obey Eq.~\eqref{eq:gw:tuning}; the scan in $\gamma$ uses the same constraint to adjust $\bar\alpha$ at fixed $M,Q$. Varying these action couplings compares different theories.
\par\endgroup

\subsection{Bound motion and circular-orbit boundaries}
\label{sec:gw:orbits}
For an equatorial neutral geodesic, the specific conserved energy $E$ and angular
momentum $L$ satisfy
\begin{equation}
 \begin{aligned}
 \dot t&=\frac E f,\qquad \dot\varphi=\frac L{r^2},\\
 \dot r^2&=R(r)=E^2-V(r),\\
 V&=f\left(1+\frac{L^2}{r^2}\right).
 \end{aligned}\label{eq:gw:geodesics}
\end{equation}
where dots in this subsection denote proper-time derivatives. Radial evolution
can equivalently be integrated as $\ddot r=-V'/2$.
Using $V'=0$ and $E^2=V$, the circular values are
\begin{equation}
 E_c^2=\frac{2f^2}{2f-rf'},\qquad
 L_c^2=\frac{r^3f'}{2f-rf'}.
 \label{eq:gw:circular}
\end{equation}
The timelike branch requires positive values of these expressions. The marginally
bound circular orbit (MBO), $E_c=1$, and the innermost stable circular orbit (ISCO)
on the outer branch are located by
\begin{align}
 2f^2-2f+rf'&=0,\label{eq:gw:mbo}\\
 3ff'+rff''-2r(f')^2&=0,\label{eq:gw:isco}
\end{align}
respectively. The relevant derivatives are evaluated from the mass equation,
\begin{align}
 f'&=\frac{2m}{r^2}-\frac{2m'}r,\qquad
 f''=-\frac{4m}{r^3}+\frac{4m'}{r^2}-\frac{2m''}r,\nonumber\\
 m''&=m'\left[\frac2r-\frac{4r^3}{r^4+r_0^4}
 +\frac{4\gamma r_0^4r^3}{(r^4+r_0^4)^2}\right].
 \label{eq:gw:derivatives}
\end{align}
This avoids numerical differentiation of an incomplete integral.

\begin{table*}[tbp]
\caption{Outer circular-orbit boundaries in ADM-mass units. The NED and RN
rows have the same $M$ and magnetic charge. All listed radii are outside the
corresponding event horizon.}
\label{tab:gw:circular}
\centering
\begin{tabular}{lrrrr}
\hline\hline
Geometry&$r_{\rm MBO}/M$&$r_{\rm ISCO}/M$&$E_{\rm ISCO}$&$L_{\rm ISCO}/M$\\
\hline
Schwarzschild&4.000000&6.000000&0.94280904&3.46410162\\
RN&2.707847&4.120766&0.92050360&2.86527817\\
NED&2.709389&4.121755&0.92051313&2.86539234\\
\hline\hline
\end{tabular}
\end{table*}

At a fixed $L$ admitting an outer potential well, let $r_u$ and $r_s$ denote the
unstable maximum and stable minimum of $V$, respectively. An eccentric orbit in
that well obeys
\begin{equation}
 \sqrt{V(r_s)}<E<\min\{1,\sqrt{V(r_u)}\},
 \label{eq:gw:bound}
\end{equation}
\begingroup\color{RevisionOrange}
The initial condition must lie in the outer allowed interval. The range $L_{\rm ISCO}<L<L_{\rm MBO}$ is useful for illustrating zoom-whirl motion. The bound-orbit calculation also includes outer wells at $L>L_{\rm MBO}$.
\par\endgroup

For infinitesimal radial oscillations about an outer circular orbit, frequencies
measured in the asymptotically normalized coordinate time are
\begin{equation}
 \Omega_\varphi^2=\frac{f'}{2r},\qquad
 \Omega_r^2=\frac{ff''}{2}-(f')^2+\frac{3ff'}{2r}.
 \label{eq:gw:epicyclic}
\end{equation}
The second expression vanishes at Eq.~\eqref{eq:gw:isco} and provides an
independent algebraic check of the stability boundary.

\subsection{Periodic trajectories and coordinate-time frequencies}
\label{sec:gw:taxonomy}
Let $r_p<r_a$ be the two roots of $R$ surrounding the outer allowed interval.
The apsidal angle and radial periods are
\begin{align}
 \Delta\varphi&=2\int_{r_p}^{r_a}\frac{L\,\mathrm dr}{r^2\sqrt R},\nonumber\\
 T_r&=2\int_{r_p}^{r_a}\frac{E\,\mathrm dr}{f\sqrt R},\qquad
 \mathcal T_r=2\int_{r_p}^{r_a}\frac{\mathrm dr}{\sqrt R}.
 \label{eq:gw:periods}
\end{align}
Here $T_r$ is a coordinate-time period and $\mathcal T_r$ a proper-time period.
The finite-eccentricity frequencies and orbit index are
\begin{equation}
 \Omega_r=\frac{2\pi}{T_r},\quad
 \Omega_\varphi=\frac{\Delta\varphi}{T_r},\quad
 \nu_{\rm orb}=\frac{\Delta\varphi}{2\pi}-1.
 \label{eq:gw:frequencies}
\end{equation}
Using the periodic-orbit taxonomy of Ref.~\cite{NEDGWLevin2008}, a primitive closed
orbit has
\begin{equation}
 \nu_{\rm orb}=w_o+\frac{v_o}{z_o},\qquad
 \Delta\varphi_{\rm closed}=2\pi[z_o(w_o+1)+v_o],
 \label{eq:gw:taxonomy}
\end{equation}
\begingroup\color{RevisionOrange}
where $0\leq v_o<z_o$ and $\gcd(z_o,v_o)=1$ for a primitive orbit. In particular, $v_o=0$ requires $z_o=1$.
\par\endgroup
The orbital closure period is $T_{\rm closed}=z_oT_r$.
The integers are distinct from the bounded electromagnetic variable $z(r)$ used
elsewhere in the article.

Both turning-point square roots are removed with
\begin{equation}
 r(\chi)=r_p+(r_a-r_p)\sin^2\frac\chi2,\qquad 0\leq\chi\leq\pi.
 \label{eq:gw:chi}
\end{equation}
Writing $B=(\mathrm dr/\mathrm d\chi)/\sqrt R$, the endpoint limits are
\begin{equation}
 B(0)=\sqrt{\frac{r_a-r_p}{R'(r_p)}},\qquad
 B(\pi)=\sqrt{\frac{r_a-r_p}{-R'(r_a)}}.
 \label{eq:gw:endpoints}
\end{equation}

We integrate $\mathrm d\tau/\mathrm d\chi=B$, $\mathrm dt/\mathrm d\chi=EB/f$, and $\mathrm d\varphi/\mathrm d\chi=LB/r^2$, reflect the outward radial branch, and repeat it $z_o$ times. We check closure against the integrated azimuth. The periodic energies use $L=(L_{\rm ISCO}+L_{\rm MBO})/2$. The plotted waveforms instead use periodic angular momenta solved at $E=0.97$. A third comparison fixes both turning radii at $r_p/M=4.5$ and $r_a/M=25$.

\begin{figure*}[tbp]
\centering
\includegraphics[width=.48\textwidth]{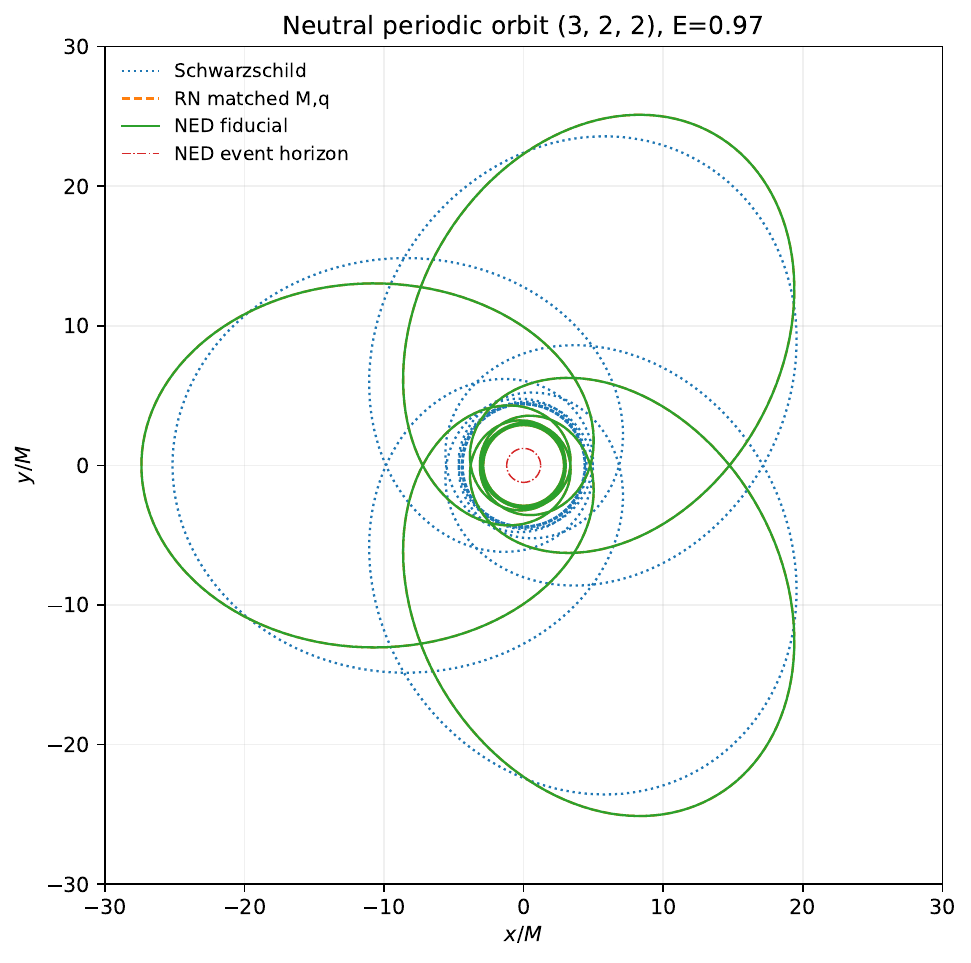}\hfill
\includegraphics[width=.48\textwidth]{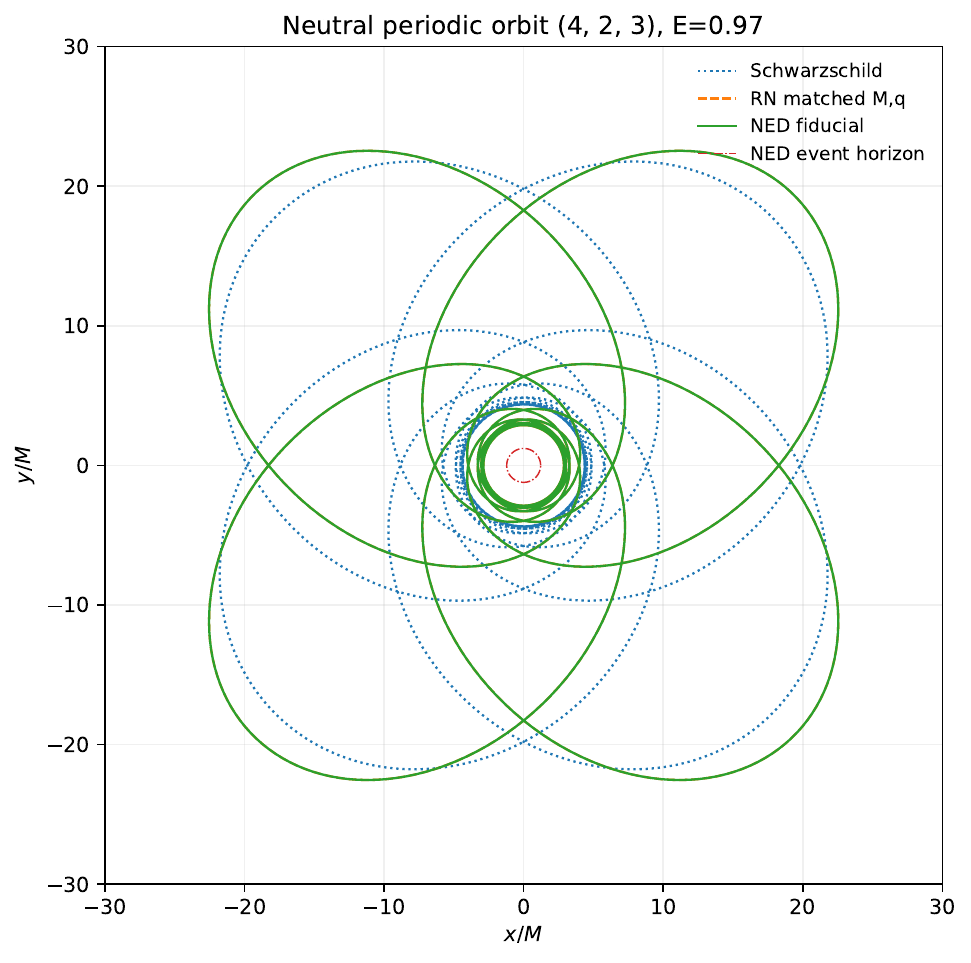}
\caption{\rev{Neutral timelike periodic trajectories at $E=0.97$. Matched RN and NED curves nearly overlap on this scale. The small circle marks the fiducial metric event horizon.}}
\label{fig:gw:orbits}
\end{figure*}

Figure~\ref{fig:gw:orbits} shows the $(3,2,2)$ and $(4,2,3)$ trajectories at $E=0.97$, where the NED and matched RN curves nearly overlap.

\begin{table*}[tbp]
\caption{\rev{Representative periodic trajectories at $E=0.97$. Each prescribed $\nu_{\rm orb}$ is reached by solving for $L$ separately in each geometry.}}
\label{tab:gw:periodic}
\centering
\begin{tabular}{llrrrrr}
\hline\hline
$(z_o,w_o,v_o)$&Geometry&$L/M$&$r_p/M$&$r_a/M$&$T_r/M$&$M\Omega_\varphi$\\
\hline
$(3,2,2)$&Schwarzschild&3.746258743&4.369258&25.149534&623.360366&0.036958311\\
&RN&3.198650078&2.888740&27.378374&576.283958&0.039977420\\
&NED&3.198834037&2.890033&27.377508&576.316716&0.039975148\\
$(4,2,3)$&Schwarzschild&3.746248030&4.365708&25.149606&628.102473&0.037512899\\
&RN&3.198621909&2.884882&27.378506&579.389772&0.040666829\\
&NED&3.198806082&2.886189&27.377640&579.423938&0.040664431\\
\hline\hline
\end{tabular}
\end{table*}

\subsection{Complete leading-quadrupole snapshots}
\label{sec:gw:quadrupole}
The kludge identifies the computed spherical coordinates with a Cartesian
trajectory in its radiation step, with
\(\bm x=(r\cos\varphi,r\sin\varphi,0)\). The
symmetric trace-free mass quadrupole and wave tensor are
\begin{equation}
 I_{ij}=\mu\left(x_ix_j-\frac13\delta_{ij}r^2\right),\qquad
 h_{ij}^{\rm TT}=\frac{2G}{c^4D_L}\frac{\mathrm d^2I_{ij}^{\rm TT}}{\mathrm dt^2}.
 \label{eq:gw:quadrupole}
\end{equation}
\begingroup\color{RevisionOrange}
The derivatives use asymptotic coordinate time, and the observer time differs by a constant retardation in this calculation. The illustration uses local source masses without cosmological redshift and keeps only leading order in $\mu/M$.
\par\endgroup

For velocities $v_i=\mathrm dx_i/\mathrm dt$ and accelerations
$a_i=\mathrm d^2x_i/\mathrm dt^2$, the derivative is evaluated analytically:
\begin{equation}
 \ddot I_{ij}=\mu\left[2v_iv_j+x_ia_j+a_ix_j
 -\frac23\delta_{ij}(v^2+\bm x\cdot\bm a)\right].
 \label{eq:gw:Qdd}
\end{equation}
Unlike a circular-amplitude prescription proportional to $r^{-1}\cos2\varphi$,
Eq.~\eqref{eq:gw:Qdd} retains radial velocities and noncircular accelerations.
In geometrized units the required coordinate derivatives follow from the
geodesic equations:
\begin{align}
 u\equiv\frac{\mathrm dr}{\mathrm dt}&=\frac fE\dot r,\qquad
 \omega\equiv\frac{\mathrm d\varphi}{\mathrm dt}=\frac{fL}{Er^2},\nonumber\\
 A_r\equiv\frac{\mathrm d^2r}{\mathrm dt^2}
 &=\frac{ff'}{E^2}R-\frac{f^2}{2E^2}V',\label{eq:gw:timeacc}\\
 \frac{\mathrm d\omega}{\mathrm dt}
 &=\frac LE\left(\frac{f'}{r^2}-\frac{2f}{r^3}\right)u.\nonumber
\end{align}
With $\bm n=(\cos\varphi,\sin\varphi,0)$ and
$\bm s=(-\sin\varphi,\cos\varphi,0)$,
\begin{equation}
 \bm v=u\bm n+r\omega\bm s,\qquad
 \bm a=(A_r-r\omega^2)\bm n+
 \left(2u\omega+r\frac{\mathrm d\omega}{\mathrm dt}\right)\bm s.
 \label{eq:gw:cartesian}
\end{equation}
These expressions remain regular at the turning points.

\begin{figure*}[tbp]
\centering
\includegraphics[width=.48\textwidth]{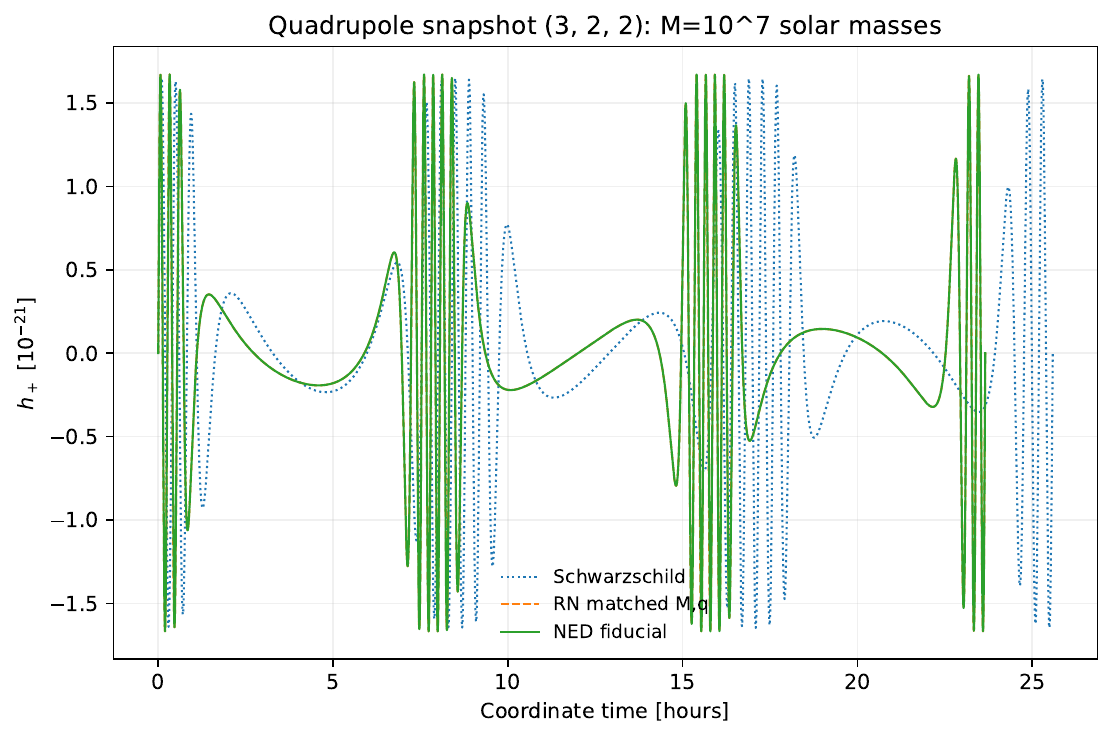}\hfill
\includegraphics[width=.48\textwidth]{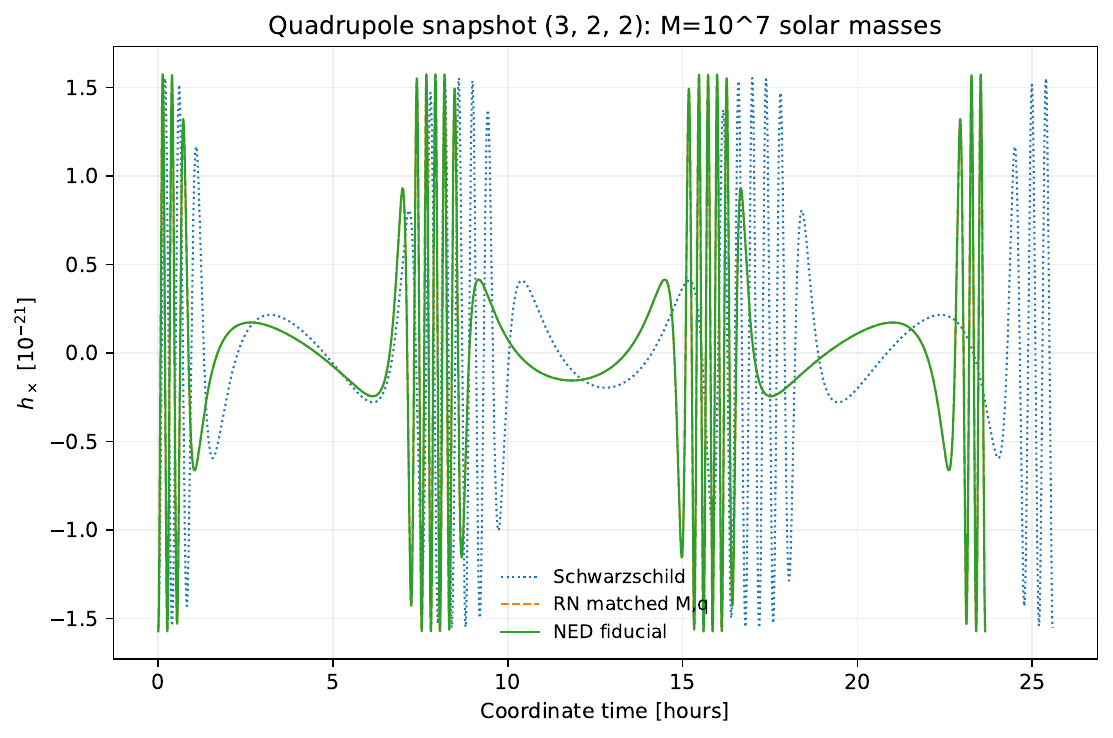}\\
\includegraphics[width=.48\textwidth]{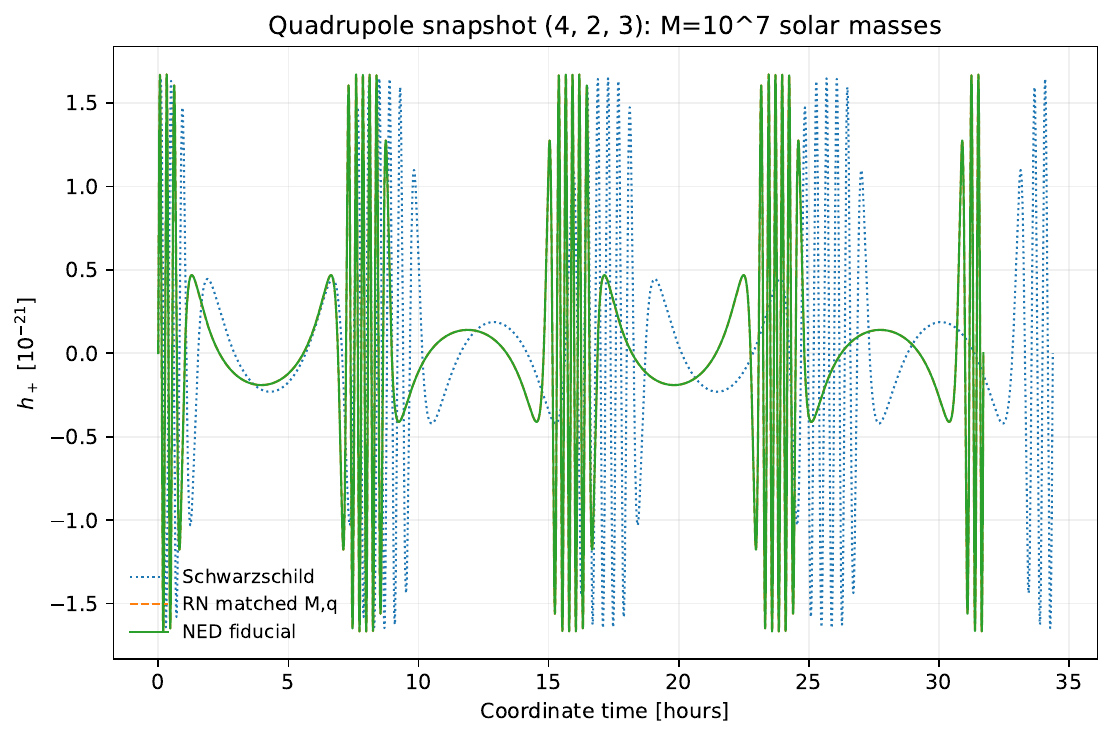}\hfill
\includegraphics[width=.48\textwidth]{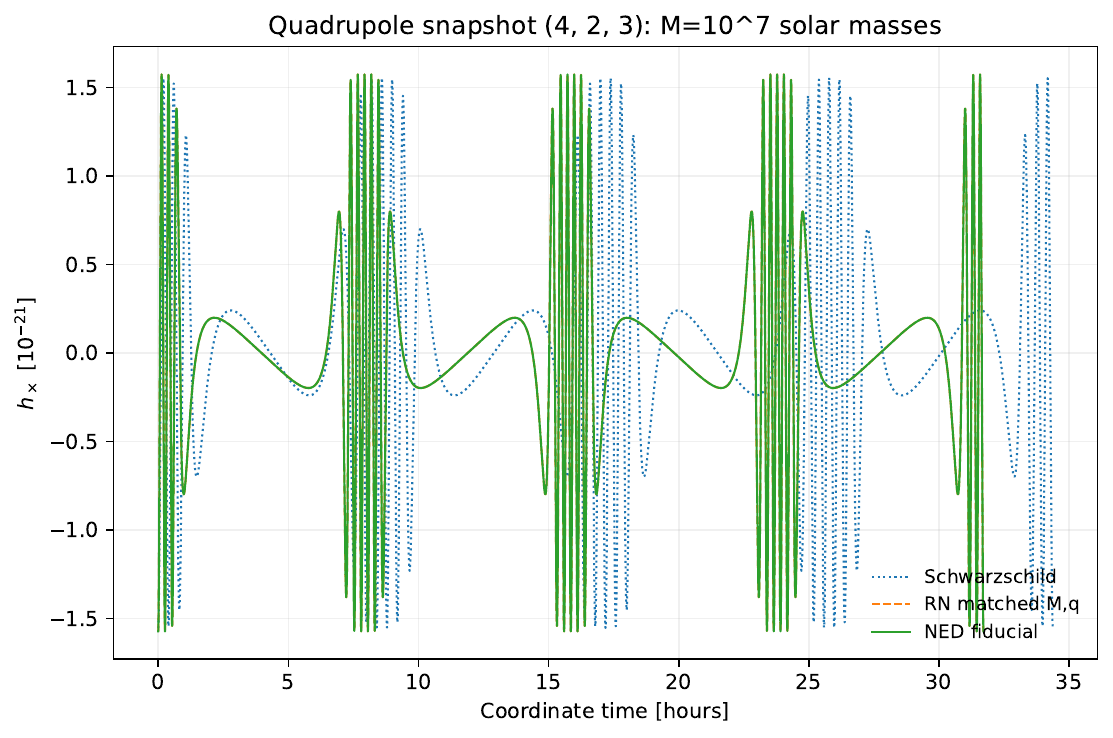}
\caption{\rev{Leading-quadrupole numerical-kludge snapshots for the two representative periodic orbits. Every trajectory begins at its periapsis with $\varphi=0$. The models share $E$ and $\nu_{\rm orb}$ and use separately tuned $L$. Curves use a common physical time scale and end at their own complete-orbit times. Figure~\ref{fig:gw:residual} resolves the small difference between NED and RN.}}
\label{fig:gw:waves}
\end{figure*}

Choose transverse observer vectors
\begin{align}
 \bm e_X&=(\cos\zeta,-\sin\zeta,0),\nonumber\\
 \bm e_Y&=(\cos\iota\sin\zeta,\cos\iota\cos\zeta,-\sin\iota).
\end{align}
The two polarizations are
\begin{align}
 h_+&=\tfrac12(e_X^ie_X^j-e_Y^ie_Y^j)h_{ij},\nonumber\\
 h_\times&=\tfrac12(e_X^ie_Y^j+e_Y^ie_X^j)h_{ij}.
 \label{eq:gw:projection}
\end{align}
\begingroup\color{RevisionOrange}
The transverse, trace-free polarization tensors implement the projection in Eq.~\eqref{eq:gw:projection}. The examples use $M=10^7M_\odot$, $\mu=10M_\odot$, $D_L=200\,\mathrm{Mpc}$, and $\iota=\zeta=\pi/4$. The conversion to physical time is
\par\endgroup
\begin{equation}
 \begin{aligned}
 t_{\rm phys}&=\frac{GM}{c^3}\frac tM,\\
 \frac{GM}{c^3}&=49.2549095\,\mathrm{s}
 \quad(M=10^7M_\odot),
 \end{aligned}\label{eq:gw:units}
\end{equation}
using the nominal solar mass parameter. The NED $(3,2,2)$ and $(4,2,3)$ complete
orbital periods are $23.65536$ and $31.71053$ hours in coordinate time. Their
maximum $|h_+|$ is approximately $1.672\times10^{-21}$ for the chosen orientation.
The high-frequency packets occur near periapsis, with low-amplitude intervals
during the outward and inward zooms. Figure~\ref{fig:gw:waves} shows both
polarizations without replacing coordinate time by proper time.

\subsection{Separating nonlinear corrections from charge effects}
\label{sec:gw:RN}
\rev{The fiducial ISCO radius is $6M$ in Schwarzschild, $4.121755M$ in NED, and
$4.120766M$ in the matched RN spacetime.} The nonlinear displacement is
\begin{equation}
 \frac{r_{\rm ISCO}^{\rm NED}-r_{\rm ISCO}^{\rm RN}}M
 =9.89147385\times10^{-4}.
 \label{eq:gw:ISCOshift}
\end{equation}
This difference is about $0.0240\%$ of the RN radius. For $(3,2,2)$ at common
$E$ and $\nu_{\rm orb}$, the analogous frequency difference is
\begin{equation}
 \frac{\Omega_\varphi^{\rm NED}}{\Omega_\varphi^{\rm RN}}-1
 =-5.68396\times10^{-5};
 \label{eq:gw:frequencyshift}
\end{equation}
for $(4,2,3)$ it is $-5.89645\times10^{-5}$. Because the frequency ratio is
fixed by the taxonomy, $\Omega_r$ changes by the same relative amount.
\begingroup\color{RevisionOrange}
The shifts compare conservative orbits at fixed energy and precession index.
\par\endgroup

An analytic expansion independently explains the small nonlinear shift. In
$M=1$ units let
\begin{equation}
 a_6=\frac{(1+\gamma)\bar\alpha Q^4}{10}.
\end{equation}
For $r_0^4/r^4\ll1$, the background gives
\begin{align}
 f&=f_{\rm RN}-\frac{a_6}{r^6}+O(r^{-10}),\nonumber\\
 \Omega_\varphi^2&=\frac1{r^3}-\frac{Q^2}{r^4}
 +\frac{3a_6}{r^8}+O(r^{-12}),\label{eq:gw:weakfrequency}\\
 \Omega_r^2&=\frac{r^3-6r^2+9Q^2r-4Q^4}{r^6}\nonumber\\
 &\quad+\frac{a_6(-12r^2-r+12Q^2)}{r^{10}}+O(r^{-12}).\nonumber
\end{align}
Writing $r_I$ for the RN ISCO, its first-order shift is therefore
\begin{equation}
 \delta r_I\simeq
 \frac{a_6(12r_I^2+r_I-12Q^2)}
 {r_I^4(3r_I^2-12r_I+9Q^2)}.
 \label{eq:gw:linearISCO}
\end{equation}

For the fiducial example this gives $\delta r_I/M=9.90573005\times10^{-4}$, within $0.144\%$ of the exact nonlinear shift in Eq.~\eqref{eq:gw:ISCOshift}.

The same-mass, same-charge strain residual compares the two snapshots at equal coordinate times. We set $t=0$ and $\varphi=0$ at each model's own periapsis and use the same polarization basis. The relativistic periapses make these residuals sensitive to the limitations of flat-space emission. A precision radiation comparison would require curvature scattering, horizon absorption, and the sourced coupling between the gravitational and electromagnetic modes.

\begin{figure*}[tbp]
\centering
\includegraphics[width=.48\textwidth]{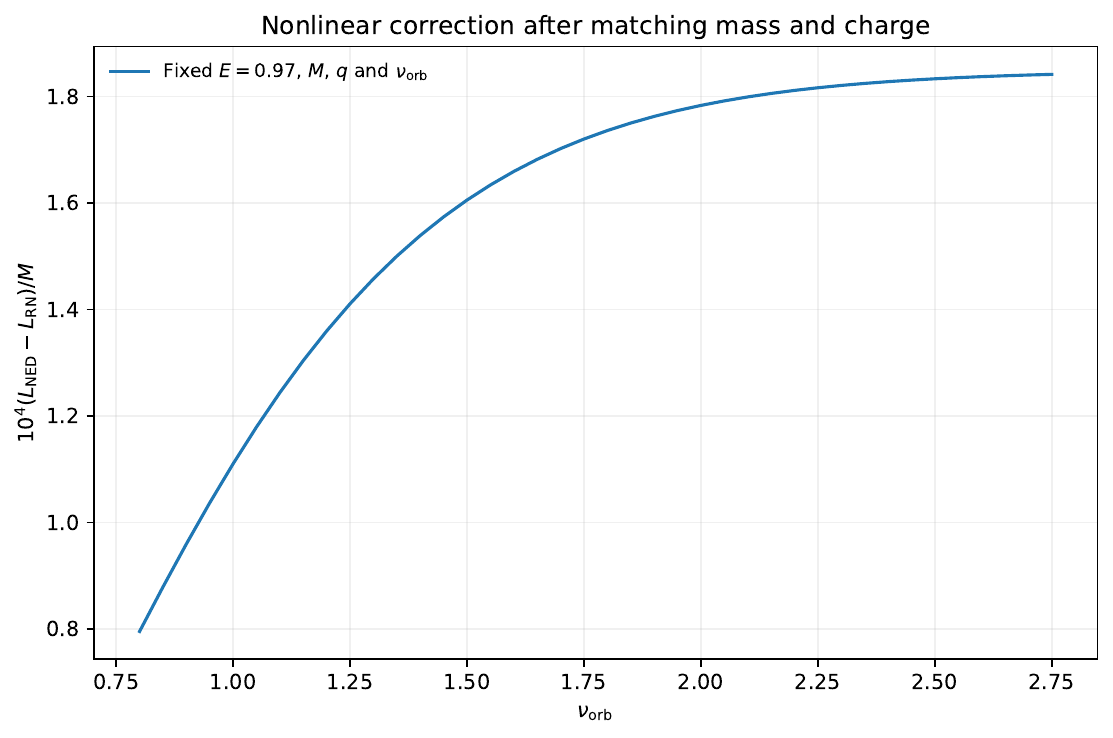}\hfill
\includegraphics[width=.48\textwidth]{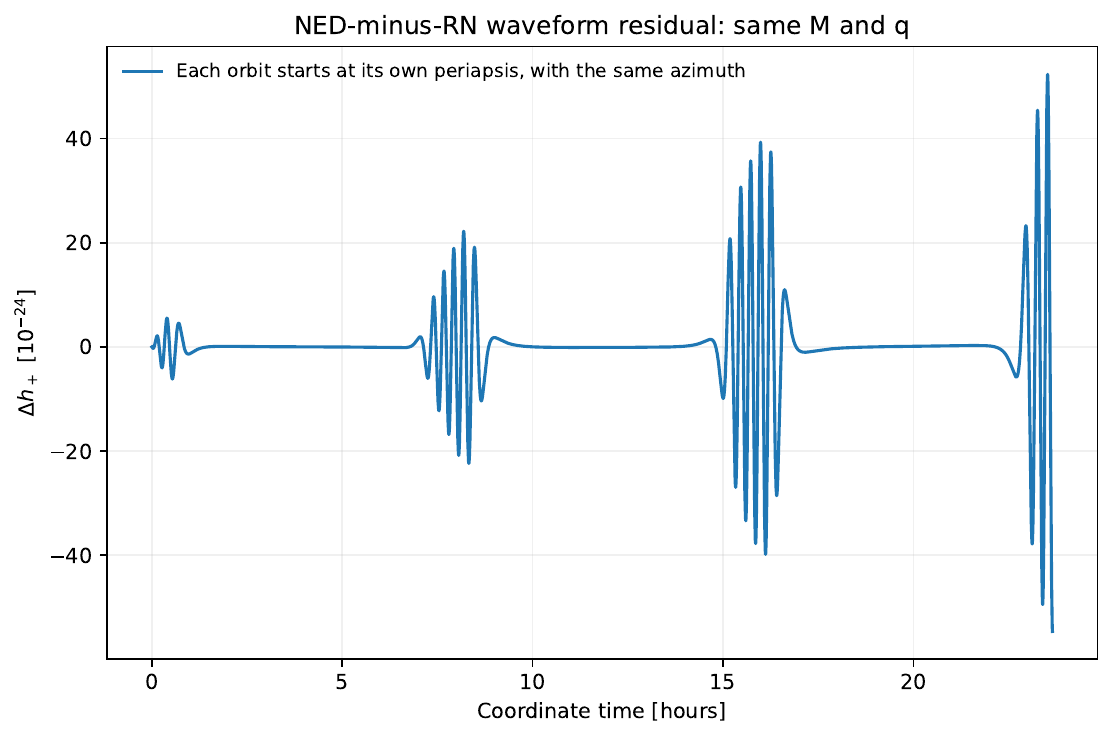}
\caption{\rev{Nonlinear corrections relative to matched RN. Left: angular-momentum shift at common $E$, $M$, $q$, and precession index. Right: difference of the $(3,2,2)$ plus-polarization snapshots at common coordinate times, initialized at their respective periapses.}}
\label{fig:gw:residual}
\end{figure*}

Figure~\ref{fig:gw:residual} shows the angular-momentum shift at fixed energy and precession index in the left panel and the $(3,2,2)$ plus-polarization residual relative to matched RN in the right panel.

\subsection{Spectral structure and a quadrupole period selection rule}
The planar quadrupole contains azimuthal dependence only through
$m=0,\pm2$. Since $r(t)$ and $\varphi(t)-\Omega_\varphi t$ are periodic with
$T_r$, its line frequencies have the form
\begin{equation}
 \omega_{mn}=m\Omega_\varphi+n\Omega_r,\qquad
 m=0,\pm2,\qquad n\in\mathbb Z.
 \label{eq:gw:harmonics}
\end{equation}
For a primitive rational orbit this implies an additional useful check:
\begin{equation}
 T_{\rm GW}=\frac{z_o}{\gcd(z_o,2)}T_r,
 \label{eq:gw:GWperiod}
\end{equation}
for a generic noncircular quadrupole waveform with no extra viewing symmetry.
To see this, after $N$ radial periods the position rotates by
$2\pi N(w_o+1+v_o/z_o)$. The quadrupole is unchanged when this rotation is an
integer multiple of $\pi$, hence when $z_o$ divides $2Nv_o$. Since
$\gcd(z_o,v_o)=1$ for a primitive orbit, $z_o$ must divide $2N$. Thus the $(3,2,2)$ waveform generally repeats after three
radial periods, whereas the $(4,2,3)$ quadrupole already repeats after two,
even though its trajectory closes only after four. In a Fourier series taken
over the complete four-leaf orbital period, all odd harmonic numbers vanish.
Higher multipoles or a nonstationary inspiral can change this conclusion.

Uniform sampling in coordinate time gives the one-sided Fourier-series amplitudes $2|\widetilde h_k|/N$. For the fiducial $(4,2,3)$ plus polarization the largest numerical odd harmonic is below $10^{-10}$ of the largest nonzero amplitude, consistent with Eq.~\eqref{eq:gw:GWperiod} at the interpolation accuracy.

\begin{figure*}[tbp]
\centering
\includegraphics[width=.48\textwidth]{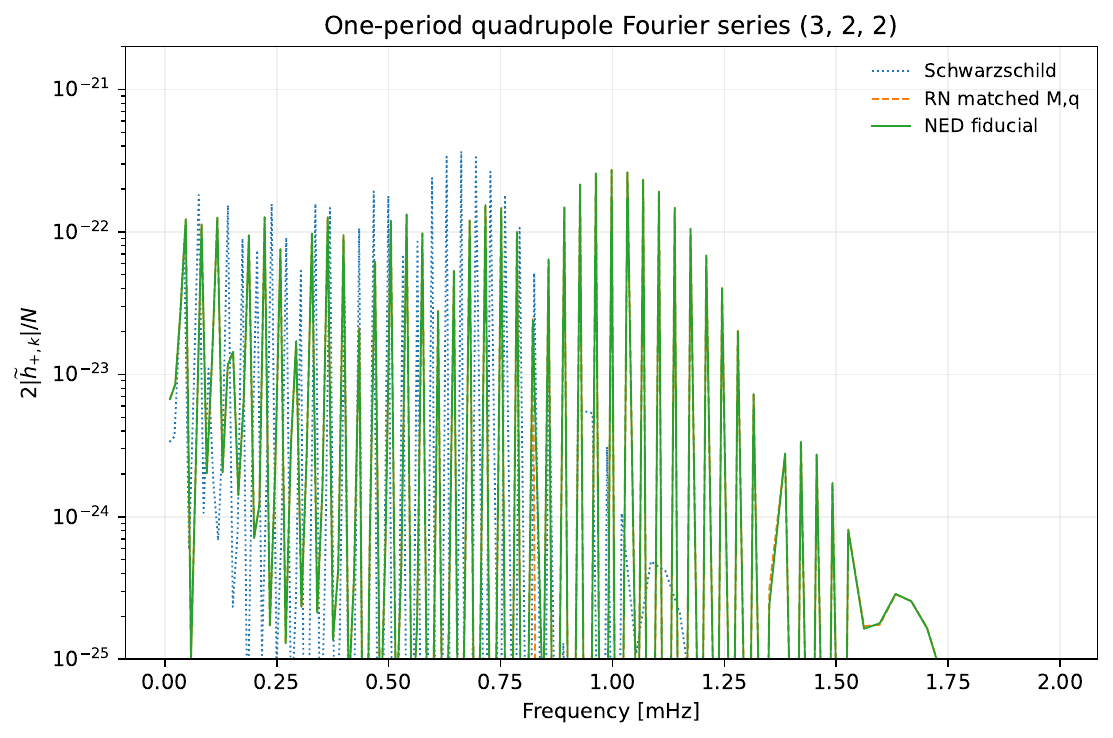}\hfill
\includegraphics[width=.48\textwidth]{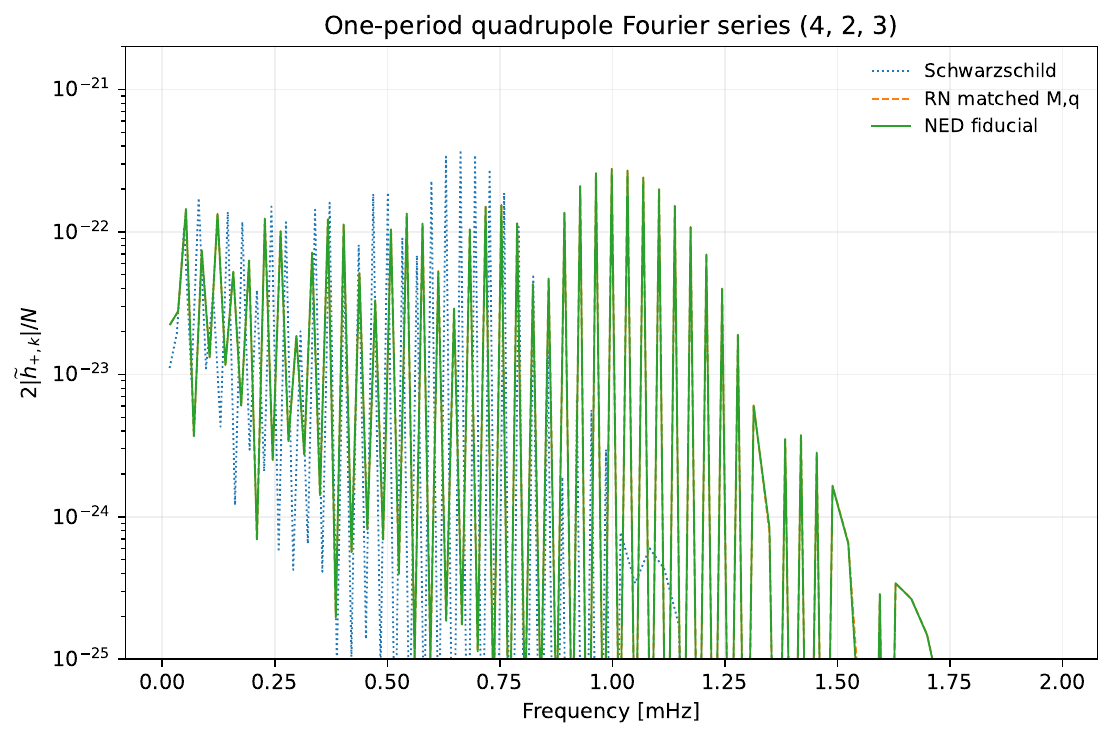}
\caption{One-complete-orbit Fourier-series amplitudes of the plus polarization,
uniformly sampled in coordinate time. The line content reflects radial and
azimuthal harmonics; for the four-leaf orbit the odd harmonics of the full-orbit
frequency vanish at quadrupole order. These spectra contain no detector model.}
\label{fig:gw:spectra}
\end{figure*}

Figure~\ref{fig:gw:spectra} compares the plus-polarization spectra and illustrates the suppression of odd full-orbit harmonics for the four-leaf orbit.

\subsection{Flux-based limits on the snapshot approximation}
\begingroup\color{RevisionOrange}
We use the standard quadrupole fluxes to estimate the change in the orbit during a snapshot~\cite{NEDGWPeters1964}:
\par\endgroup
\begin{equation}
 \begin{aligned}
 \mathcal P&=\frac15\left\langle I_{ij}^{(3)}I_{ij}^{(3)}\right\rangle,\\
 \mathcal F_J&=\frac25\epsilon_{zjk}
 \left\langle I_{j\ell}^{(2)}I_{k\ell}^{(3)}\right\rangle.
 \end{aligned}\label{eq:gw:flux}
\end{equation}
\begingroup\color{RevisionOrange}
The brackets are coordinate-time averages. We evaluate the third derivatives using analytic Cartesian jerks. These fluxes provide an a posteriori loss estimate on the fixed trajectory.
\par\endgroup

Over one complete fiducial orbit, with $\epsilon=10^{-6}$, the estimates are
\begin{equation}
 \begin{array}{c|cc}
 (z_o,w_o,v_o)&|\Delta E|/E&|\Delta L|/L\\\hline
 (3,2,2)&2.5843\times10^{-6}&5.4037\times10^{-6}\\
 (4,2,3)&3.5713\times10^{-6}&7.4313\times10^{-6}
 \end{array}
 \label{eq:gw:losses}
\end{equation}
\begingroup\color{RevisionOrange}
The relevant small scale for a near-separatrix trajectory is $d=E_{\rm sep}(L)-E$, where $E_{\rm sep}(L)=\sqrt{V(r_u,L)}$. Along the unstable circular sequence,
\par\endgroup
\begin{equation}
 \frac{\mathrm dE_{\rm sep}}{\mathrm dL}=\Omega_u,
 \qquad \Delta d\simeq\Omega_u\Delta L-\Delta E.
 \label{eq:gw:gap}
\end{equation}
\begingroup\color{RevisionOrange}
The fiducial gaps are $d=1.8863\times10^{-5}$ and $1.4154\times10^{-5}$. Equation~\eqref{eq:gw:flux} gives $\Delta d/d=-0.0215$ and $-0.0382$ over a complete orbit. The fractional changes of the gaps are much larger than those of $E$ or $L$. Following many cycles in this regime requires the dissipative orbital evolution.
\par\endgroup

\subsection{Isometric electromagnetic deformations and verification}
At fixed $M,q,\alpha,\gamma$, the second-invariant couplings leave $f$ unchanged.
Consequently, at fixed neutral-orbit initial data and source parameters,
\begin{equation}
 \left.\partial_\eta h_{+,\times}^{\rm NK}\right|_{M,q,\alpha,\gamma}=0,
 \qquad
 \left.\partial_\delta h_{+,\times}^{\rm NK}\right|_{M,q,\alpha,\gamma}=0.
 \label{eq:gw:null}
\end{equation}
\begingroup\color{RevisionOrange}
The invariance follows because the kludge uses the trajectory and source parameters at fixed geometry. The sourced coupled wave equations contain second-invariant derivatives, which can affect excitation, propagation, and radiation reaction.
\par\endgroup

\begingroup\color{RevisionOrange}
The calculation covers eight primitive orbit types. Ten symbolic residuals vanish, including the mass equation, angular Einstein equation, circular-orbit reduction, epicyclic frequency, and radial jerk. The radial mass integral and production quadrature agree to floating-point precision. A 55-digit series calculation agrees in precession index to $2\times10^{-11}$ and coordinate radial period to $10^{-9}M$. An independent proper-time integration conserves the energy invariant to $2.5\times10^{-14}$ and agrees in radius to $1.2\times10^{-10}M$. The 24 fixed-energy periodic trajectories reach their starting points within
 $10^{-9}M$. In the Schwarzschild and Newtonian limits, the code recovers the elliptic apsidal angle and circular quadrupole luminosity $32\epsilon^2/(5r^5)$ in $M=1$ units.
\par\endgroup

\section{Numerical methods and verification}\label{sec:numerics}
\subsection{Background, optical, and thermodynamic calculations}
The calculations use dimensionless radii whenever possible. Direct quadrature of $I_\gamma$ from the center avoids subtracting the finite self-energy from an almost equal tail at small $r$. At large radius, a convergent tail representation is used. Independent comparisons employ the original radial integral and the incomplete-beta series in Eq.~\eqref{eq:weightedbeta}. Horizon finding uses the proven single minimum to bracket the two roots separately, rather than a fixed grid that could miss a nearly extremal pair. A separate 70-decimal-digit calculation checks the example mass and both horizons. Full-radial curvature functions are evaluated in forms that avoid cancellation in $1-f$ near the center.

\begingroup\color{RevisionOrange}
Twenty-one symbolic checks cover the material derivatives, principal matrix, energy inequalities, Einstein equations, mass expansions, optical series, and thermodynamic variations. The three mass evaluations agree to within $2.5\times10^{-15}$ on the tested grid of five deformation values and seven radii. The angular Einstein residual is below $4.5\times10^{-16}$, the high-precision horizon comparison below $9\times10^{-16}$, and the Smarr residual below $9\times10^{-15}$ in the fiducial units. Finite-difference estimates of the first-law derivatives agree to $5\times10^{-12}$. The full-deflection integrals used in Sec.~\ref{sec:equalcapture} were evaluated with turning-point regularization and compared to the local logarithmic expansion and the large-impact-parameter limit.
\par\endgroup

\begingroup\color{RevisionOrange}
The optical search uses analytic derivatives and 220 logarithmically spaced radii between $y_+(1+10^{-7})$ and $\max[100,20y_+,50\max(e,1)^{1/4}]$. The representative curves use a finer grid. The second derivative classifies the sign-changing extrema found by the search.
\par\endgroup

\subsection{Polarized-transfer calculations}
\begingroup\color{RevisionOrange}
For the polarized transfer we check the characteristic eigenvectors, Hamiltonian rays, Stokes identities, and Maxwell screen transport. Refined polar images and quadrature in the logarithmic distance from a capture edge control the signed cancellation in the modal aperture integrals.
\par\endgroup

\subsection{Neutral-orbit and quadrupole calculations}
The orbital and radiation calculations form a separate verification chain, described in Sec.~\ref{sec:gw}. Circular-orbit boundaries are checked against the epicyclic-frequency condition, and turning-point quadrature is compared with an independent proper-time geodesic integration and a high-precision exterior series. The conserved geodesic quantities and unrescaled orbital closure provide checks on the trajectories. Coordinate-time derivatives of the mass quadrupole are evaluated from the velocity and acceleration expressions, and the flux calculation additionally uses analytic Cartesian jerks. Uniform coordinate-time sampling is used for the Fourier-series amplitudes; the quadrupole period selection rule in Eq.~\eqref{eq:gw:GWperiod} provides an independent check on the allowed harmonic content.

\begingroup\color{RevisionOrange}
The orbit checks include ten symbolic identities, Schwarzschild apsidal motion, and the Newtonian circular quadrupole luminosity. The snapshot limitations are quantified by the loss-to-separatrix-gap estimate in Sec.~\ref{sec:gw}.
\par\endgroup

\section{Discussion and conclusions}\label{sec:conclusion}
\begingroup\color{RevisionOrange}
The mass tuning and the characteristic degeneracy constrain different parts of the magnetic solution. Tuning to the electromagnetic self-energy removes the central curvature divergence. The monopole still has a singular field, and a transverse characteristic degenerates at a finite radius. Our uniform ordering places that radius behind the outer horizon of every regular black hole in the specified asymptotically flat family. Positive exterior response coefficients then satisfy the established sufficient conditions for coupled linear mode stability on the nonextremal branch. At fixed mass and charge, increasing the deformation along regular solutions moves the two horizons together and lowers the extremal charge-to-mass ratio.

At fixed geometry, the two-invariant interaction separates electromagnetic observables from the spacetime background. An exact convex, strictly increasing locus specifies the couplings that give the same capture edge for both polarizations. The large-radius differential bending coefficient selects a unique member of this locus when the background is known. In the fiducial example the radial instability of the two optical circular rays also differs at equal capture. At $\delta=10^3$, the successive full-turn offsets have limiting ratios of $0.0080161$ and $0.0090497$. The capture radius, near-critical winding, and weak polarization-dependent deflection therefore probe different features of the same characteristic potentials.

An incoherent source resolves the modes along radial and tangential screen axes. Uniform backlighting gives a fully polarized annulus whose orientation reverses as the coupling crosses the equal-capture locus. In the prescribed thin-sheet images, different emitting crossings and Doppler weights change the mode balance. Beam averaging reduces the narrow polarization features. A prediction for a specific accretion flow would require the plasma dynamics and microscopic modal emissivities.

The magnetic first law and Smarr relation follow by varying the unconstrained solution family. Restricting the first law to the mass-tuned branch leaves the area entropy intact. The neutral-orbit comparisons use the same mass constraint in the regular NED examples. At fixed $M,q$, the fiducial nonlinear ISCO shift is $0.024\%$ relative to Reissner--Nordstr\"om, and the azimuthal-frequency shifts of the two matched periodic examples are of order $6\times10^{-5}$. The quadrupole emissivity retains eccentric motion, but propagation and dissipation in the coupled system require sourced Einstein--NED perturbations. At the stated mass ratio the modeled losses are small relative to the conserved orbital quantities and already appreciable relative to the separatrix gap.
\par\endgroup

\begin{acknowledgments}
A. \"O. and R. C. P.  acknowledges networking support from COST Actions CA21106 (CosmicWISPers), CA22113 (THEORY-CHALLENGES), CA21136 (CosmoVerse), CA23130 (BridgeQG), CA23115 (RQI), CA24139 (SCALES), CA24153 (EPIGRAPHY), CA24101 (FuSe),  CA25172  (AIFORIA), and CA24149 (EXPAND) funded by COST (European Cooperation in Science and Technology). G.L. acknowledges networking support from COST Actions CA23130 (BridgeQG). A. \"O. thanks Eastern Mediterranean University, TUBITAK, and ULAKBIM.
\end{acknowledgments}

\section*{AI Use Disclosure}

ChatGPT-6.2 (OpenAI) assisted in checking scientific derivation, interpretation, code of figures, and revision of manuscript text. The authors are responsible for the final scientific content.

\section*{Data availability}
There is no data availability.

\appendix
\section{Geometric identities and integral details}\label{app:geometry}
The matter variation fixes the normalization used throughout. At fixed $F_{\mu\nu}$,
\begin{equation}
 \delta\cF=\tfrac12F_{\mu\rho}F_\nu{}^\rho\delta g^{\mu\nu},\qquad
 \delta\cG=\tfrac12\cG g_{\mu\nu}\delta g^{\mu\nu}.
\end{equation}
Together with $\delta\sqrt{-g}=-\tfrac12\sqrt{-g}g_{\mu\nu}\delta g^{\mu\nu}$, these relations give Eq.~\eqref{eq:stress}. Variation of $F_{\mu\nu}=2\nabla_{[\mu}A_{\nu]}$, followed by integration by parts, gives Eq.~\eqref{eq:Maxwell}; its overall Maxwell-sign factor cancels from the source-free equation.

For the metric in Eq.~\eqref{eq:metric}, the independent mixed Einstein components are
\begin{align}
 G^t{}_t=G^r{}_r&=\frac{rf'+f-1}{r^2},\\
 G^\theta{}_\theta=G^\varphi{}_\varphi&=\frac{f''}{2}+\frac{f'}r.
\end{align}
Inserting Eq.~\eqref{eq:massansatz} gives
\begin{equation}
 G^t{}_t+\Lambda=-\frac{2m'}{r^2},\qquad
 G^\theta{}_\theta+\Lambda=-\frac{m''}r,
\end{equation}
which fixes the signs and factors in Eqs.~\eqref{eq:mprime}-\eqref{eq:angular}. The curvature scalars used in the numerical checks are
\begin{align}
 R&=-f''-\frac{4f'}r+\frac{2(1-f)}{r^2},\\
 R_{\mu\nu}R^{\mu\nu}
 &=2\left(-\frac{f''}{2}-\frac{f'}r\right)^2
 +2\left(\frac{1-f-rf'}{r^2}\right)^2,\\
 \mathscr K&=(f'')^2+4\left(\frac{f'}r\right)^2
 +4\left(\frac{1-f}{r^2}\right)^2.
\end{align}
The trace equation provides an independent identity,
\begin{equation}
 R=4\Lambda+8(\cF\ell_{\cF}-\ell).
\end{equation}
This identity is insensitive to the Schwarzschild integration term in the Ricci scalar, while the Kretschmann invariant detects its central divergence.

For the substitution $t=r_0^4/(s^4+r_0^4)$, direct differentiation gives
\begin{equation}
 \frac{s^2\dd s}{s^4+r_0^4}
 =-\frac{1}{4r_0}t^{-3/4}(1-t)^{-1/4}\dd t.
\end{equation}
The endpoints $s=r$ and $s=\infty$ map to $t=z(r)$ and $t=0$, respectively, fixing the sign and coefficient in Eq.~\eqref{eq:massbeta}. At $z=1$, the Euler integral for the confluent hypergeometric function gives Eq.~\eqref{eq:selfenergy}. At small $r$, writing $t_r=r^4/r_0^4$ gives
\begin{equation}
 \ell(r)=-\frac{\ee^{-\gamma}}\alpha
 \left[1+(\gamma-1)t_r+O(t_r^2)\right],
\end{equation}
which integrates to Eq.~\eqref{eq:mcore}. At large $r$, each term in Eq.~\eqref{eq:Lseries} produces a definite power in $m'$ and fixes Eq.~\eqref{eq:massasympt} after imposing $m(\infty)=M$.

\section{An explicit bound used in the ordering proof}\label{app:ordering}
The $\gamma=0$ integral is elementary:
\begin{align}
 I_0(y)={}&\frac{1}{4\sqrt2}
 \ln\!\left(\frac{y^2-\sqrt2y+1}{y^2+\sqrt2y+1}\right)\nonumber\\
 &+\frac{1}{2\sqrt2}
 \left[\arctan(\sqrt2y-1)+\arctan(\sqrt2y+1)\right].
\end{align}
The additive constant is zero because the two arctangents cancel at $y=0$. Hence
\begin{equation}
 D_0(13/8)=\frac{(13/8)^3}{1+(13/8)^4}-I_0(13/8).
\end{equation}
Evaluating this explicit expression with outward interval arithmetic gives the enclosure
\begin{equation}
 0.02649<D_0(13/8)<0.02650.
\end{equation}
\begingroup\color{RevisionOrange}
The accompanying code records a tighter interval. Together with the unique zero of $D_0$, the enclosure proves $y_e(0)>13/8$. The bound on $y_\chi$ is algebraic since $y_\chi(1)^4=\sqrt{14}+3<(13/8)^4$.
\par\endgroup

For completeness, the sign estimate for the root monotonicity can be made uniform. At $0<x\leq1/3$ and $0\leq\gamma\leq1$,
\begin{equation}
 \partial_\gamma P_\gamma\leq-5x+2x^2+3x^3
 \leq-4x<0.
\end{equation}
Also $P_\gamma(1/3)\leq P_0(1/3)=0$, so every root lies in that interval. These inequalities, the implicit derivative in Eq.~\eqref{eq:Dgamma}, and the elementary bound above complete the parameter-uniform proof.

\section{Thermodynamic differentiation checks}\label{app:thermo}
At fixed $q,\alpha,\gamma,\Lambda$, the derivative of the horizon mass is
\begin{equation}
 \frac{\partial M}{\partial r_h}
 =\frac12-\frac{\Lambda r_h^2}{2}+r_h^2\ell(r_h)
 =2\pi r_hT_H.
\end{equation}
The equality verifies the entropy term without using a mass-dependent coupling. At fixed $r_h$, $\partial\cF/\partial q=q/s^4$, which gives Eq.~\eqref{eq:Phi}. Differentiating with respect to each nonlinear coupling gives Eq.~\eqref{eq:conjugates}.

A direct proof of the scaling identity avoids relying solely on dimensional reasoning. For $\Lambda=0$, combine Eqs.~\eqref{eq:Phi}, \eqref{eq:conjugates}, and \eqref{eq:couplingidentities} to obtain
\begin{align}
 q\Phi_m+2\alpha\mathcal A_\alpha
 &=\int_{r_h}^{\infty}s^2(2\ell-4\cF\ell_{\cF})\dd s\nonumber\\
 &=-r_h^3\ell(r_h)-\int_{r_h}^{\infty}s^2\ell\dd s.
\end{align}
Here $(s^3\ell)'=3s^2\ell-4s^2\cF\ell_{\cF}$ and $s^3\ell\to0$ at infinity. Since $2T_HS=r_h/2+r_h^3\ell(r_h)$, Eq.~\eqref{eq:Smarr} follows immediately. Finally,
\begin{equation}
 \frac{\partial T_H}{\partial r_h}
 =\frac{-1-\Lambda r_h^2+2m'(r_h)-2r_hm''(r_h)}{4\pi r_h^2},
\end{equation}
which fixes the denominator in Eq.~\eqref{eq:Cq}. These relations hold in the full solution family and can subsequently be pulled back to the regularity constraint.

\bibliographystyle{apsrev4-2}
\makeatletter
\auto@bib@empty 

\bibliography{references}
\makeatother
\end{document}